\documentclass[a4paper,UKenglish,cleveref, autoref,thm-restate,nolineno]{socg-lipics-v2021}

\hideLIPIcs

 \title{Compressed and Approximate \\
   Degree-Rips Bifiltrations}

\titlerunning{Compressed and Approximate Degree-Rips Bifiltrations}

\author{Ángel Javier Alonso}{CUNEF Universidad, Madrid, Spain}{angel.alonso@cunef.edu}{https://orcid.org/0000-0002-5822-546X}{}

\author{Michael Kerber}{Institute of Geometry, Graz University of Technology, Austria}{kerber@tugraz.at}{https://orcid.org/0000-0002-8030-9299}{Austrian Science Fund (FWF) grant P 33765-N}

\authorrunning{Alonso and Kerber}


\Copyright{Alonso, Kerber}

\usepackage{mathtools}

\AddToHook{cmd/appendix/before}{\crefalias{section}{appendix}}

\newcommand{\diam}{\mathrm{diam}}
\newcommand{\R}{\mathbb{R}}

\newcommand{\deff}{\emph}
\DeclareMathOperator{\ins}{ins}
\DeclareMathOperator*{\argmin}{arg\,min}

\DeclareMathOperator{\VR}{VR}
\DeclareMathOperator{\DR}{DR}

\DeclareMathOperator{\SDR}{SDR}

\DeclareMathOperator{\CDR}{\mathcal{DR}}
\DeclareMathOperator{\CUDR}{\mathcal{UDR}}

\DeclareMathOperator{\Vor}{Vor}

\newcommand{\eps}{\varepsilon}
\newcommand{\spread}{\Delta}

\newcommand{\smin}{s_\mathrm{min}}
\newcommand{\smax}{s_\mathrm{max}}

\providecommand\given{}
\newcommand\SetSymbol[1][]{%
  \nonscript\:#1\vert
  \allowbreak
  \nonscript\:
  \mathopen{}}
\DeclarePairedDelimiterX\Set[1]\{\}{%
  \renewcommand\given{\SetSymbol[]}
  #1
}

\usepackage{tikz-cd}
\usetikzlibrary{arrows}
\usepackage[ruled,vlined, linesnumbered]{algorithm2e}

\makeatletter
\newcommand{\restatelink}[1]{%
  \begingroup
  \let\restatelink@head\thmhead
  \def\thmhead##1##2##3{\hyperref[thmt@@#1]{\restatelink@head{##1}{##2}{##3}}}%
  \csname #1\endcsname*%
  \endgroup}
\makeatother

\begin{document}

\maketitle

\begin{abstract}
  The degree-Rips bifiltration extends the standard Vietoris-Rips filtration by
  incorporating a density parameter. However, like the Vietoris-Rips filtration,
  it suffers from a combinatorial explosion in size, which makes its computation
  difficult for many datasets. In this paper, we introduce efficient methods to
  compute significantly reduced representations of degree-Rips bifiltrations
  that preserve their homology either exactly or approximately. As for the exact
  methods, we use collapses, extending the theory of (filtration-)domination,
  to efficiently remove redundant edges and vertices. As for the approximate
  methods, we introduce the \emph{sparse degree-Rips bifiltration}, a 
  construction that yields a $(1+\epsilon)$-approximation for low-dimensional
  metric spaces, and combines the collapse-based methods
  introduced here with the sparsification of the Vietoris-Rips filtration by
  Cavanna, Jahanseir, and Sheehy. For metric spaces of bounded doubling
  dimension, this
  approximation has linear size $O(n)$ and can be computed in
  $O(n \log\spread)$ time, where $n$ is the size and $\spread$ the spread of the input.

  These exact and approximate methods can be combined, and we have implemented
  them both. In turn, this implementation allows us to compute a minimal
  presentation of the homology of the degree-Rips bifiltration for 
  thousands of points.
\end{abstract}

\section{Introduction}
\begin{figure}
  \centering
  \includegraphics[width=8cm]{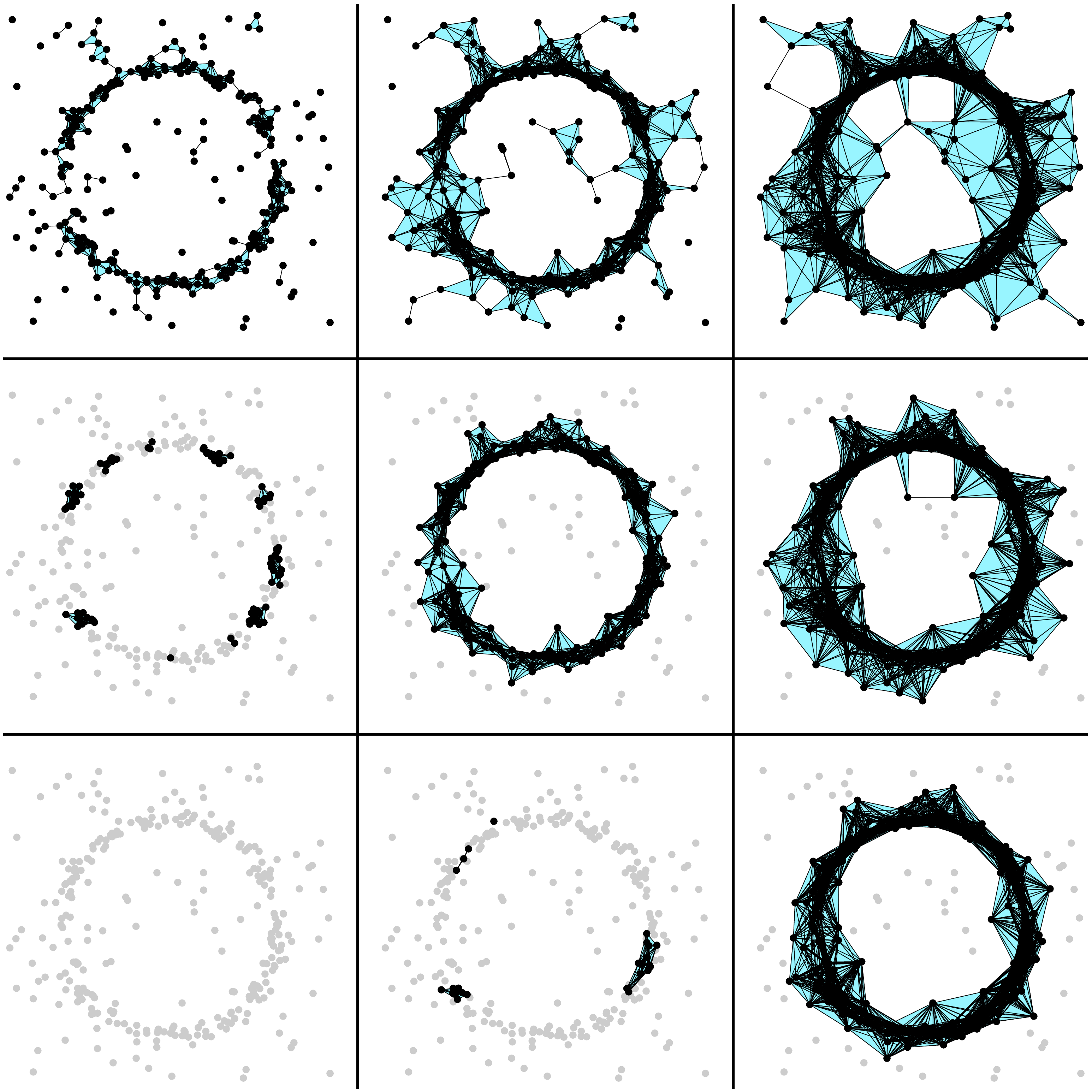}
  \caption{A degree-Rips bifiltration at 9 scales. The upper row
    corresponds to the Vietoris-Rips filtration. In the lower rows,
    the gray vertices are not in the complex because they do not have
    sufficiently many neighbors at the given scale.}
  \label{fig:deg-rips-illu} 
\end{figure}

The degree-Rips bifiltration, introduced by Lesnick and
Wright~\cite{lesnickInteractiveVisualization2D2015}, is a standard construction
in multiparameter persistence~\cite{botnanIntroductionMultiparameterPersistence2023}. It extends the Vietoris-Rips filtration, one of the most studied filtrations in
topological data analysis, by adding a second parameter expressing the local
density of a vertex. See Figure~\ref{fig:deg-rips-illu} for an illustration.

However, the degree-Rips bifiltration suffers from some of the same shortcomings
as the Vietoris-Rips filtration. In particular, the sheer number of simplices
slows down its computation already for moderately-sized inputs. This problem is
magnified by the additional second parameter. We hence aim to compute
significantly smaller surrogates of degree-Rips bifiltrations that preserve the
homological properties either exactly or approximately.

Fast algorithms for degree-Rips bifiltrations are useful for several reasons.
They are defined on arbitrary metric spaces (without further data
attached to the points), making them widely applicable in data analysis tasks.
They also enjoy favorable stability
properties~\cite{blumbergStability2ParameterPersistent2024,rolleStableConsistentDensitybased2024}
under small perturbations of the metric space. Moreover, degree-Rips
bifiltrations are closely related to the popular
DBSCAN~\cite{esterDensitybasedAlgorithmDiscovering1996} and
HDBSCAN~\cite{campelloDensityBasedClusteringBased2013} clustering algorithms.
Finally, there is a rapidly growing collection of fast methods for two-parameter
persistent homology including minimal presentations~\cite{lesnickComputingMinimalPresentations2022,fugacciCompression2parameterPersistent2023,bll-efficient},
decomposition into
indecomposables~\cite{deyDecomposingMultiparameterPersistence2025}, and
visualization~\cite{lesnickInteractiveVisualization2D2015}. A fast
implementation for degree-Rips bifiltrations enables the application
of all these techniques to general metric space data.

\subparagraph{Contributions.}
We introduce, implement, and experimentally evaluate techniques to significantly
reduce representations of degree-Rips bifiltrations. Our techniques preserve the
homology of the bifiltration either exactly or approximately. In either case,
our methods are inspired by advances to compress the Vietoris-Rips filtration,
but the second parameter and the structure of the degree-Rips bifiltration
impose new challenges. In~\cref{sec:deg-rips-bifiltrations}, we review the
degree-Rips bifiltration and describe its structure in terms
of~\deff{staircases}, used throughout.

For our exact methods, in~\cref{sec:domination} we refine the framework by
Alonso, Kerber, and
Pritam~\cite{alonsoFiltrationDominationBifilteredGraphs2023}. Their approach
looks for edges that are \deff{filtration-dominated} by a vertex, meaning that
the edge can be removed without changing the homology of the induced clique
complex (following a long line of
research~\cite{boissonnatStrongCollapsePersistence2018,boissonnatComputingPersistentHomology2019,glisseSwapShiftTrim2022}).
The framework does not apply to degree-Rips bifiltrations directly, but an
extension is rather straightforward (as the authors
of~\cite{alonsoFiltrationDominationBifilteredGraphs2023} point out). However,
this extension alone is insufficient for a practically efficient solution. We
combine it with a variant of vertex
domination~\cite{boissonnatStrongCollapsePersistence2018} and with a faster
domination test for edges that exploits the structure of degree-Rips
bifiltrations.

For our approximate methods, in~\cref{sec:approximations} we introduce an
approximation of the degree-Rips bifiltration of a metric space $X$ that has
linear size $O(|X|)$ and can be computed in $O(|X| \log\spread)$, for fixed
approximation error $\epsilon\in (0, 1)$ and bounded doubling dimension of $X$
(see~\cref{sec:approximations} for definitions). We combine the geometric
approach of previous linear size approximations of the Vietoris-Rips
filtration~\cite{sheehyLinearsizeApproximationsVietoris2013,cavannaGeometricPerspectiveSparse2015} with the domination
techniques developed here. In fact, we use the domination techniques to obtain an approximation that, like degree-Rips, is given by the clique complexes of an underlying bifiltration of graphs; a straightforward application of the geometric techniques~\cite{cavannaGeometricPerspectiveSparse2015} would not have this property. This enables us to combine the exact and approximate methods: one can first approximate and then, using the exact methods of~\cref{sec:domination}, compress the approximation.

\begin{figure}
  \centering
  \includegraphics[width=6cm]{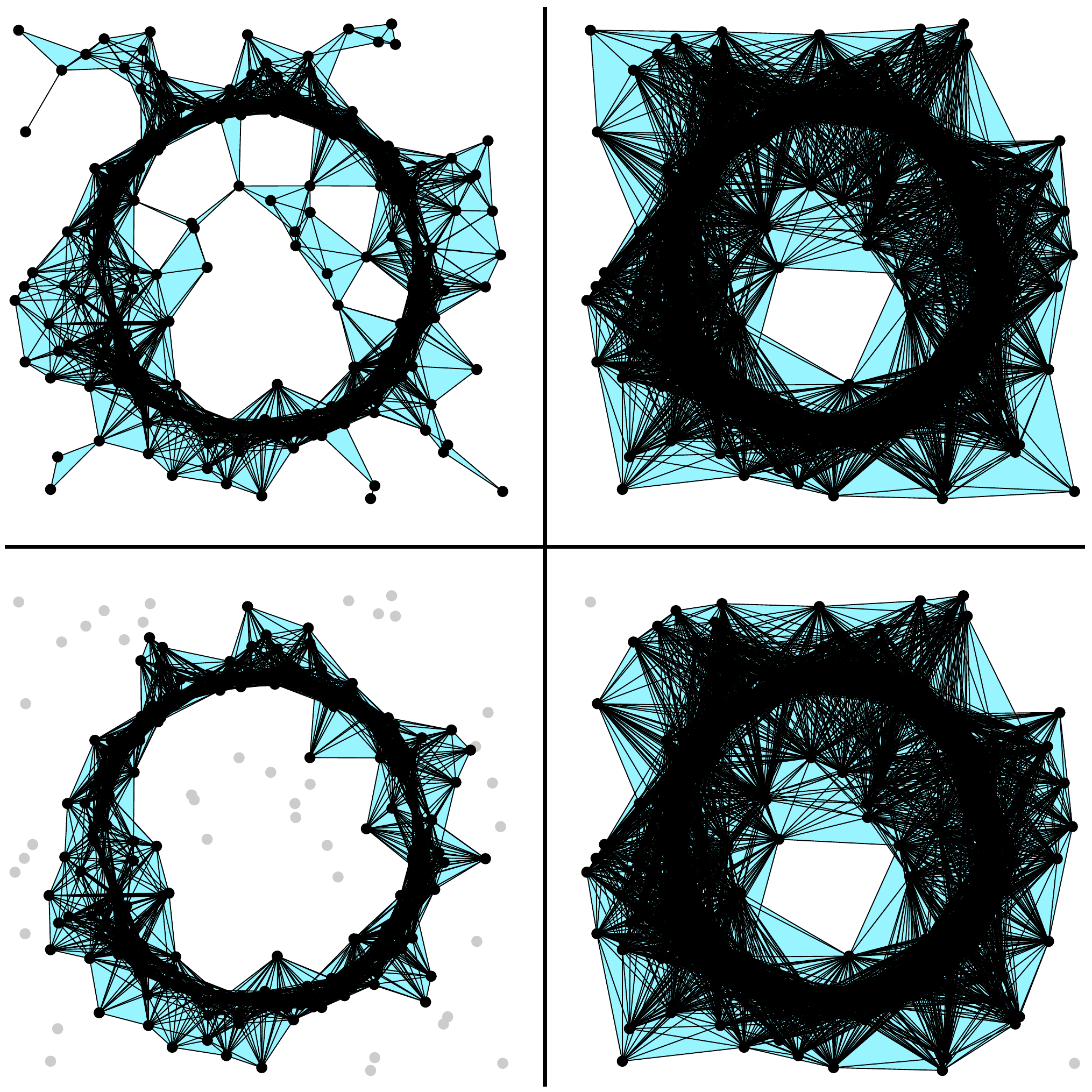}
  
  \includegraphics[width=6cm]{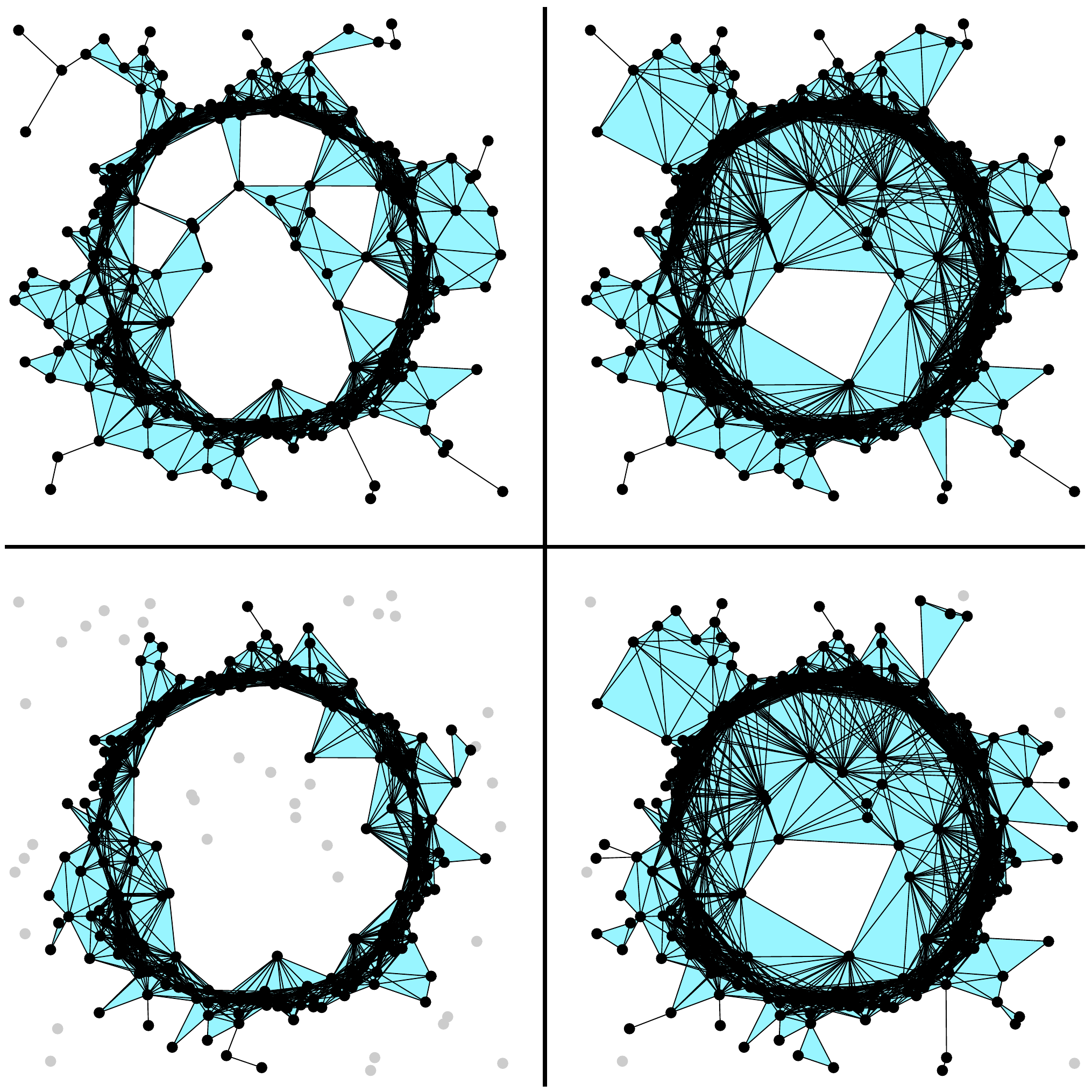}
  \hspace{1cm}
  \includegraphics[width=6cm]{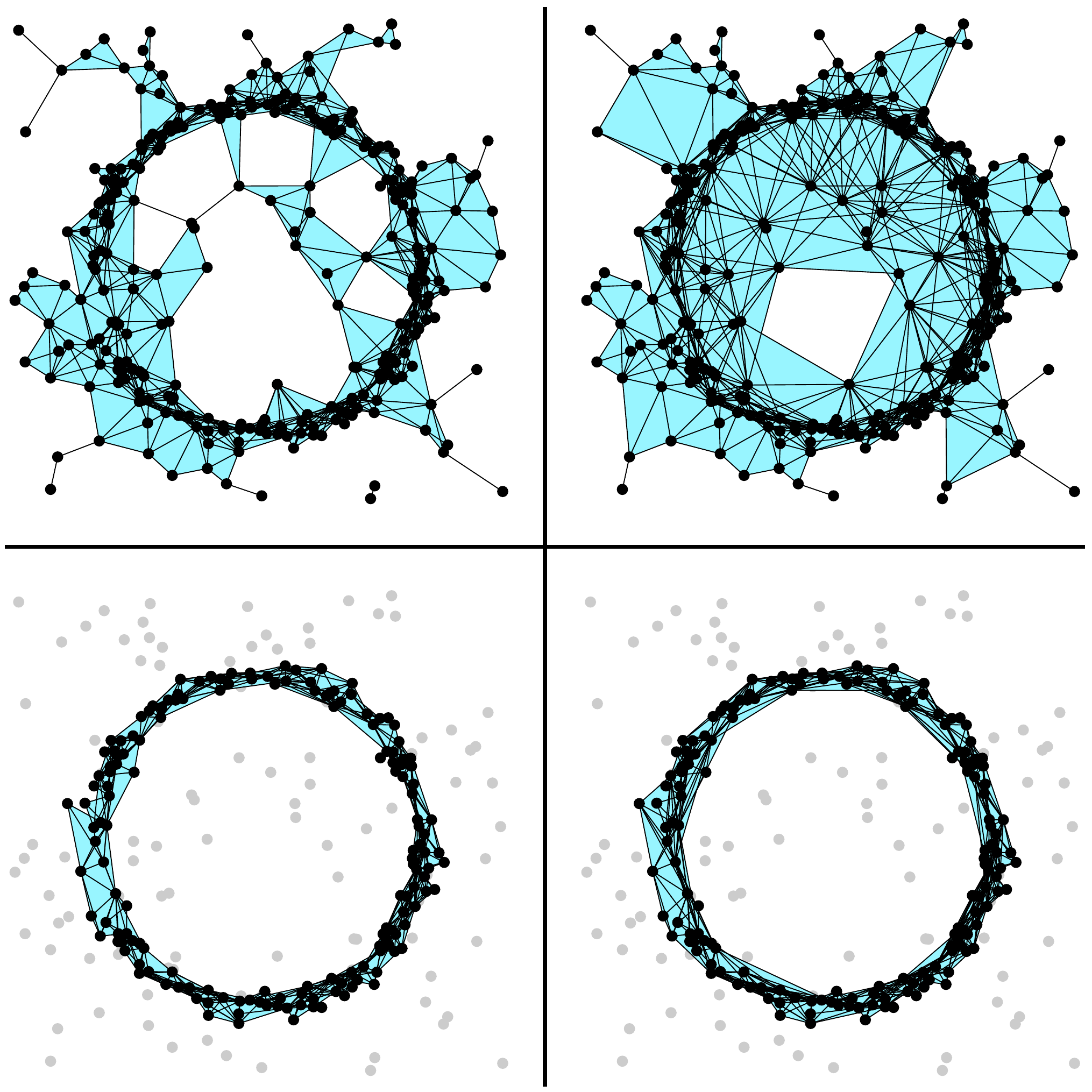}
  \caption{Top: A full degree-Rips bifiltration at four scales.
    The bottom row shows the outcome of our method: Left: the compressed
    homology-preserving bifiltration at the same scales. Right: the complexes of a $(1+\epsilon)$-approximation with $\epsilon=0.5$.}
  \label{fig:method-illu} 
\end{figure}

\begin{figure}
  \centering
  \includegraphics[width=0.45\textwidth]{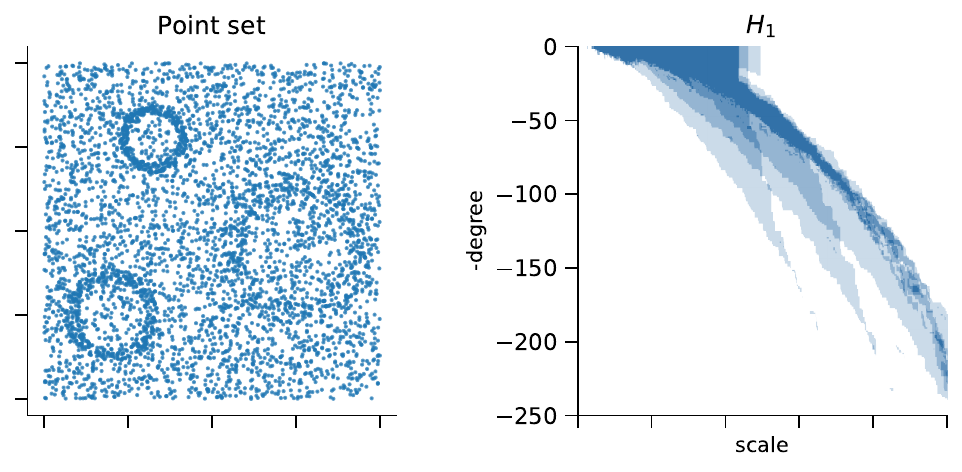} \quad %
  \includegraphics[width=0.45\textwidth]{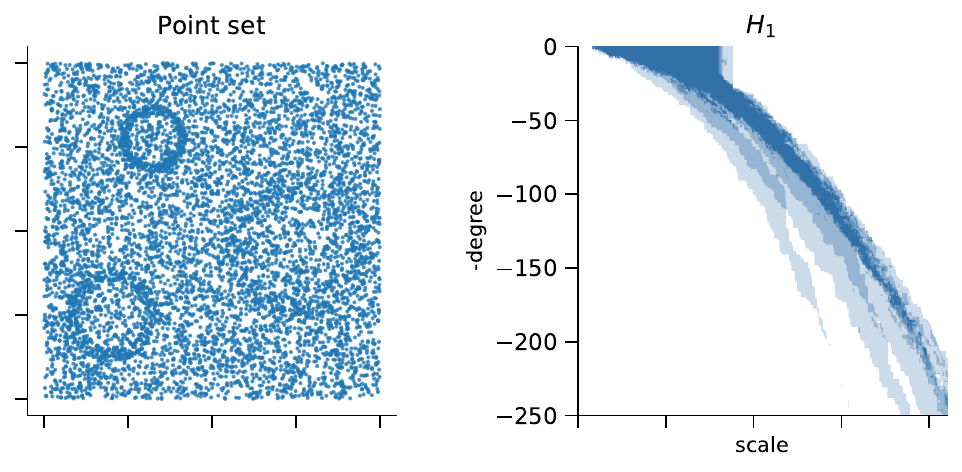}
  \caption{\textit{First:} $5000$ points in $\R^2$, $1000$ sampled from three annuli and
$4000$ sampled uniformly in the square (sampled with
\texttt{multipers}~\cite{multipers}). \textit{Second:} Hilbert function plot of the
$1$-homology of the \textit{sparse} degree-Rips bifiltration
(see~\cref{sec:approximations}) with $\epsilon = 0.5$. Note the three peaks
corresponding to the three annuli. \textit{Third:} $8000$ points, $1000$ from three
annuli, $7000$ uniformly, $\epsilon = 0.5$. \textit{Fourth:} Analogous Hilbert
function plot. Hilbert function plotted with the
scripts of \texttt{2pac}~\cite{bll-efficient}.}\label{fig:three_annulus}
\end{figure}

We carefully implemented the methods presented in Sections~\ref{sec:domination}
and~\ref{sec:approximations}~-- see Figure~\ref{fig:method-illu} for an illustration.
We report on our experimental findings in Section~\ref{sec:experiments}.
Combining our techniques yields significant speed-ups over the baseline approach
and makes computing compressed degree-Rips bifiltrations for thousands of points
feasible. We also integrated our algorithm into a larger pipeline that computes
a minimal presentation of the degree-Rips bifiltration of a point cloud for a
fixed homology dimension. Our prototype shows significant speed-ups compared to
existing software;
see also Figure~\ref{fig:three_annulus} for an example.

\section{Degree-Rips bifiltrations}
\label{sec:deg-rips-bifiltrations}

Let $(X,d)$ be a finite metric space of $n$ points, which we often drop from the
notation. For any $s\in\R$, the \emph{Vietoris-Rips} complex at scale $s$ is
\[\VR(s)\coloneqq\{\sigma\subseteq X\mid \diam(\sigma)\leq 2s\},\]
where $\diam(\sigma)$ is the \emph{diameter} of $\sigma\subset X$: the maximal pairwise distance between points in $\sigma$.

The degree-Rips construction combines $\VR(s)$ with the $k$-nearest neighbor
distance, denoted by $d^k(x)$ for $x\in X$, where $1\leq k\leq n$. Then $d^1(x)=0$ because $d(x,x)=0$, $d^2(x)$ is the distance to the closest
neighbor of $x$ in $X\setminus\{x\}$, and $d^n(x)$ the distance to the
farthest.

Now, for $s\in\R$ and $k\in\{1,\ldots,n\}$, letting $X(s,k)\coloneqq\{x\in X\mid d^k(x)\leq 2s\}$ be the points in $X$ with at least $k$ points within distance $2s$, we define the \emph{degree-Rips complex} as
\[\DR(s,k)\coloneqq\VR(s)[X(s,k)]\]
where $\VR(s)[Y]$ is the subcomplex induced by the subset $Y\subseteq X$. The
$\DR(s,k)$ assemble into a bifiltration, denoted by $\DR$: for $s\leq s'$ and
$k\geq k'$, we have $X(s,k)\subseteq X(s',k')$ and $\VR(s)\subseteq \VR(s')$,
implying $\DR(s,k)\subseteq \DR(s',k')$. Note the contravariance in the second
argument. It is convenient to extend the second parameter to $\R$ by setting
\[\DR(s,k)\coloneqq\begin{cases}
\DR(s,\lceil k\rceil) & 1\leq k\leq n\\
\DR(s,1) & k<1\\
\emptyset & k>n
\end{cases}
\]
Note that $X(s,k)$ is precisely the set of points $x$ that have degree at least $k-1$ (i.e., at least $k-1$ incident edges) in $\VR(s)$. This is the notion behind the name degree-Rips~\cite{lesnickInteractiveVisualization2D2015}.

\subparagraph{Staircases.}
The \emph{domain} of a simplex $\sigma$ is the set of grades $(s,k)\in\R^2$ such that $\sigma\in \DR(s,k)$. For a grade $(s,k)$ we usually refer to $s$ as its \emph{scale} and to $k$ as its \emph{order}. All the simplices and their domains describe the entire bifiltration. We characterize the domains of the simplices in the degree-Rips bifiltration in terms of \deff{staircases} next.

\begin{figure}
  \centering
  \includegraphics[width=8cm]{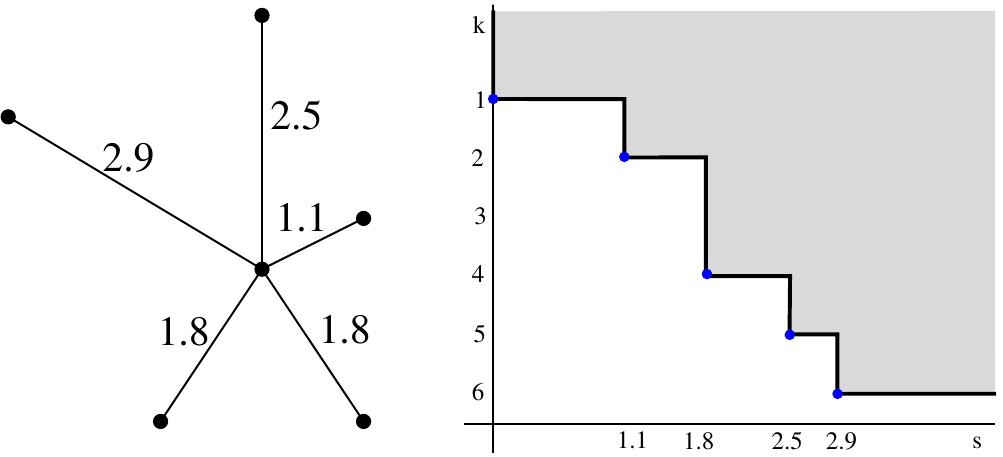}
  \caption{Left: a metric space with $6$ points and the distance to the middle point displayed. Right: The domain of the middle vertex in the degree-Rips bifiltration is the grey area, bounded by a staircase (the corners are marked). Note that the staircase size is only $5$, even though there are 6 points, because two points have the same distance to the middle point.}\label{fig:staircase_vertex}
\end{figure}

Let $\sigma=\{x\}$ be a $0$-simplex or \emph{vertex}.
For a fixed $k\in\{1,\ldots,n\}$, $\sigma$ is in $\DR(s,k)$ if and only if
$s\geq d^k(x)/2$. Since $\DR$ is a bifiltration, the domain of $\sigma$ contains
the \emph{upset} of $(d^k(x)/2,k)$, which is all grades $(s,t)$ with
$s\geq d^k(x)/2$ and $t\leq k$. In fact, the domain of $\sigma$ is precisely the
union of all upsets of $(d^1(x)/2,1), \ldots, (d^n(x)/2,n)$. See
Figure~\ref{fig:staircase_vertex}. In this and all upcoming pictures, we
draw the scale parameter along the $x$-axis and the parameter $k$ downwards
along the $y$-axis. The reflection of the $k$-axis is due to its contravariance
and ensures that the upset of a grade is drawn as an upper-right quadrant.

As seen in Figure~\ref{fig:staircase_vertex}, the boundary of the domain has the
shape of a staircase whose lower-left corners are (some of) the $(d^k(x)/2,k)$. We
refer to the lower-left corners as \deff{corners}, and
call the number of corners the \emph{size} of the staircase. A vertex staircase generically has size $n$; it is smaller if $x$ has points at equal distance. We abuse notation for $\sigma=\{x\}$ and refer to the domain/staircase of $\sigma$ as the domain/staircase of $x$, and call them \emph{vertex staircases}.

\begin{figure}
  \centering
  \includegraphics[width=8cm]{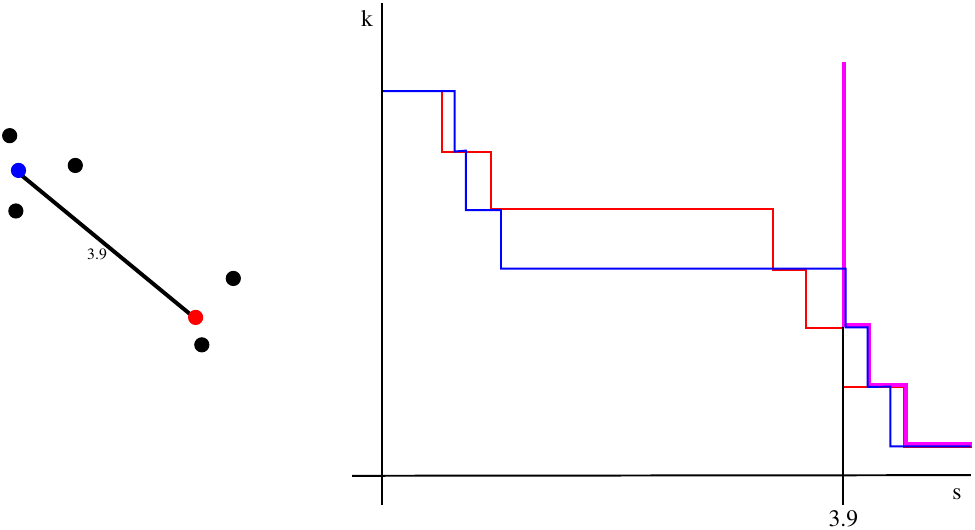}
  \caption{Example of the staircase of the edge displayed on the left. The vertex staircases of the two endpoints are displayed. The edge staircase is the thick purple curve on the right.}\label{fig:staircase_edge}
\end{figure}

For a $1$-simplex (an \emph{edge}) $\sigma=\{x,y\}$, we observe that $\sigma\in \DR(s,k)$ if and only if two conditions are satisfied: $s\geq d(x,y)/2$ (so that $\sigma$ lies in $\VR(s)$) and also, $d^k(x)\leq 2s$ and $d^k(y)\leq 2s$ (so that $\sigma\subseteq X(s,k)$). The second condition is equivalent to saying that $(s,k)$ lies in the intersection of the domains of $x$ and $y$. Moreover, the intersection of vertex domains is bounded by a staircase as well, namely the upper envelope of the staircases of $x$ and $y$. More generally, we refer to the upper envelope of a set of staircases as their \emph{upper staircase}. Hence, the domain of $\sigma$ is bounded by the vertical line $s=d(x,y)/2$ and the upper staircase of the two endpoints. This boundary again results in a staircase which we call the staircase of $\sigma$. See Figure~\ref{fig:staircase_edge} for an illustration. We will refer to staircases of $1$-simplices as \emph{edge staircases}.

Similarly, $p$-simplices with $p\geq 2$ have a staircase that bounds their domain with the same construction: For a $p$-simplex $\sigma$ with diameter $D$ and facets $\tau_0,\ldots,\tau_p$, the staircase of $\sigma$ is induced by the upper staircase of $\tau_0,\ldots,\tau_p$ and the vertical line $s=D/2$.%
\footnote{For degree-Rips, we could equivalently take the upper envelope of the vertices of $\sigma$. However, this will not be the case for all upcoming compressed versions, so we stick to the definition via facet staircases.}

The observation that the domain of every simplex of the degree-Rips bifiltration is bounded by a staircase leads to the following definition.
\begin{definition}\label{def:staircase-bifiltration}
  A \emph{staircase graph} is a graph $G$ with positively weighted edges, where
  each vertex is decorated with its staircase (i.e., a finite sequence of grades
  encoding its corners).

We write $G(s,k)$ for the graph of all
vertices and edges whose domain contains $(s,k)$.

  The \emph{staircase bifiltration of $G$} is the bifiltration given by taking at grade $(s,k)$ the clique complex of $G(s,k)$: the domain of every simplex is induced by the upper staircase of its facets and the vertical line $s=D$, with $D$ the maximal weight in the clique.
\end{definition}
Indeed, we obtain the degree-Rips bifiltration for $(X,d)$ as the staircase bifiltration using the complete graph on $X$ with edge weights given by $d/2$, and using the vertex staircases $(d^1(x)/2,1),\ldots,(d^n(x)/2,n)$ for all $x\in X$.

\subparagraph{Computing staircase bifiltrations.}
We aim to compute a staircase bifiltration. By that, we mean listing the simplices in the bifiltration, where each simplex has a unique index, together with a list of indices of its facets and a list of grades encoding its staircase.

We can compute the upper staircase of a fixed number of staircases in time
proportional to their size by traversing the staircases from left to right---we
omit details of the simple procedure. With that primitive, it is easy to compute
the staircase bifiltration of a staircase graph $G$: Construct the clique
complex inductively on dimension, finding the cofacets of a simplex $\sigma$ by
intersecting the neighbor lists of the vertices of $\sigma$. Whenever a new
clique is found, compute the upper staircase of the facets and intersect with
the line $s=D$ with $D$ the maximal weight in the clique.\footnote{For dimension
  $2$ and higher, the vertical line can be skipped since the weight of the
  simplex is equal to the weight of one of its facets.} In particular, this
applies to the degree-Rips bifiltration.

\begin{figure}
  \centering
  \includegraphics[width=8cm]{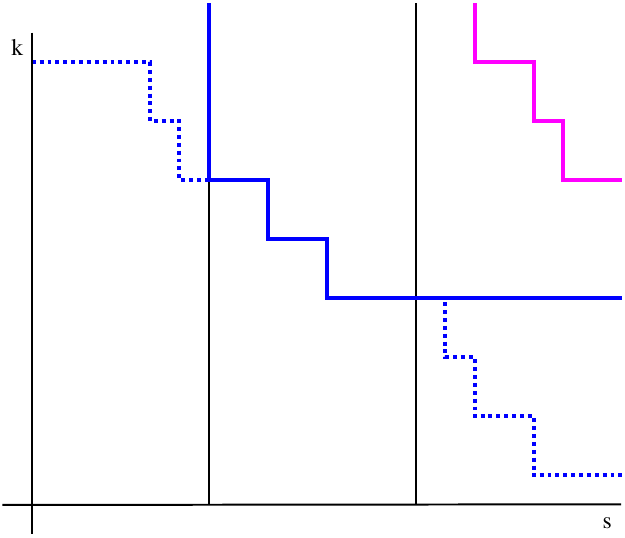}
  \caption{When restricting the scales to the range given by the two vertical lines, the vertex staircase (blue dashed) simplifies to the solid blue staircase. Note that the staircase of all cofaces of that vertex also necessarily starts at or after $\smin$. 
If an edge has a staircase as the purple one in the figure, it is removed because it lies on the right of $\smax$.}\label{fig:scale_restrict}
\end{figure}

Vietoris-Rips filtrations are often computed in a restricted interval of scales $[\smin,\smax]$ for efficiency. This means that all simplices with scale value smaller than $\smin$ are inserted at $\smin$, and all simplices with scale value larger than $\smax$ are ignored. A similar procedure for the degree-Rips case goes as follows: For every vertex $x$, remove all $(d^i(x)/2,i)$ from its staircase if $d^i(x)/2\notin [\smin,\smax]$. Instead, add a step at $(\smin, k(x))$, where $k(x)$ is the number of points contained in the $2\smin$-ball around $x$. Moreover, remove all edges $(x,y)$ in $G$ for which $d(x,y)>2\smax$. See Figure~\ref{fig:scale_restrict}. The staircase bifiltration of the modified graph $G$ gives the scale-restricted degree-Rips bifiltration.

\section{Exact methods: domination}\label{sec:domination}

Degree-Rips bifiltrations face two main challenges. First, they generally have
too many edges and hence too many cliques, even if the scale range is
restricted, like the Vietoris-Rips filtration. Second, their computation requires computing the upper staircases of each simplex, which is costly because the staircases generically have linear size in the number of points.

We mitigate this by computing a smaller, equivalent bifiltration. We do so by
considering two operations on a staircase graph $G$: removing an edge or
removing one or more grades from a vertex staircase. In this section, we give
criteria under which these modifications of $G$ yield an equivalence, in the
following sense.

\subparagraph{Subfiltrations and equivalence.}
A \emph{subfiltration} of a bifiltration $X$ is a bifiltration $Y$ such that $Y(s,k)$ is a subcomplex of $X(s,k)$ for every $(s,k)$. We call $Y$ \emph{equivalent} to $X$ if the inclusion $Y(s,k)\to X(s,k)$ is a homotopy equivalence for all $(s,k)$.

This definition of equivalence is a special case of the following definition, adapted from~\cite{blumbergUniversalityHomotopyInterleaving2023}. Two bifiltrations $A$ and $B$ are \deff{weakly equivalent}, denoted $A\simeq B$, if there exists a bifiltration $C$ and homotopy equivalences $f_{s,k}\colon C(s,k)\to A(s,k)$ and $g_{s,k}\colon C(s,k)\to B(s,k)$ such that the following diagram commutes for all $s'\geq s$ and $k'\leq k$,
\begin{equation*}
  \begin{tikzcd}
    A(s,k)\dar & C(s,k) \rar\lar\dar & B(s,k) \dar \\
    A(s',k') & C(s',k') \rar\lar & B(s',k').
  \end{tikzcd}
\end{equation*}
See~\cite[Def 1.6]{blumbergUniversalityHomotopyInterleaving2023} for details in greater generality. Weak equivalence implies in particular that the persistence modules obtained from the bifiltrations by applying homology are isomorphic.

\begin{figure}
  \centering
  \includegraphics[width=6cm]{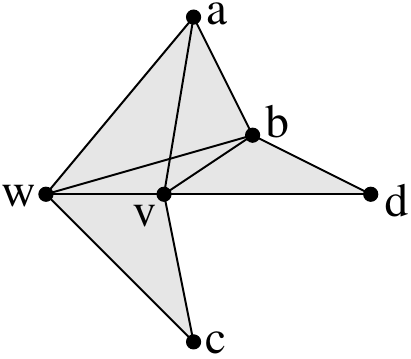}
  \caption{Vertex $v$ dominates $w$.
  Collapsing $\{v,w,a,b\}$ (with its free face $\{w,a,b\}$), then the three triangles $\{v,w,a\}$, $\{v,w,b\}$, and $\{v,w,c\}$ (with $\{w,a\}$, $\{w,b\}$, and $\{w,c\}$), and finally the edge $\{v,w\}$ (with $\{w\}$), results in the clique complex of the original graph minus $w$.}
  \label{fig:vertex_domination}
\end{figure}

\subparagraph{Domination in graphs.}
For a (simple) graph $G$, we write $N_G(v)$ for the set of \emph{neighbors} of a vertex $v$, that is, all vertices that share an edge with $v$, together with $v$ itself. The following definition is the basis of our methods~\cite[Lemma 2]{boissonnatComputingPersistentHomology2019}, inspired by \deff{strong collapses}~\cite{barmakStrongHomotopyTypes2012}.
\begin{definition}
  A vertex $v$ \emph{dominates} $w$ in $G$ if $v\neq w$ and $N_G(w)\subseteq N_G(v)$.
\end{definition}
See Figure~\ref{fig:vertex_domination}. If $w$ is dominated by a vertex in $G$, then the clique complex over $G$ and over $G' \coloneqq G - w$ are homotopy equivalent, per the following lemma; see~\cite[Lemma 2]{boissonnatComputingPersistentHomology2019} and~\cite{boissonnatStrongCollapsePersistence2018}.

\begin{lemma}\label{lem:domination_collapse}
  Let $G$ be a graph, and $w$ be dominated in $G$. Then the clique complex of $G$ collapses to the clique complex of $G-w$
  (where $w$ and all its cofaces are removed).
\end{lemma}

\subsection{Vertex pruning}

For a staircase graph $G$, it is not
difficult to see that removing a vertex that is dominated at every graph
$G(s,k)$ at which it is present yields an equivalent bifiltration. However, in
degree-Rips bifiltrations, all points are isolated for small scale values, so no
vertex is dominated throughout. Still, it is useful to know that a vertex $v$
will dominate $w$ \emph{eventually}. This motivates the following definition,
which appears to be new.

\begin{definition}\label{def:domination_new}
  Let $G$ be a staircase graph. For $s_0\in\R$ and two vertices $v,w\in G$, we say that \emph{$v$ dominates $w$ from $s_0$ on} if $v$ dominates $w$ in every $G(s,k)$ containing $w$ with $s\geq s_0$.
\end{definition}

\begin{figure}
  \centering
  \includegraphics[width=6cm]{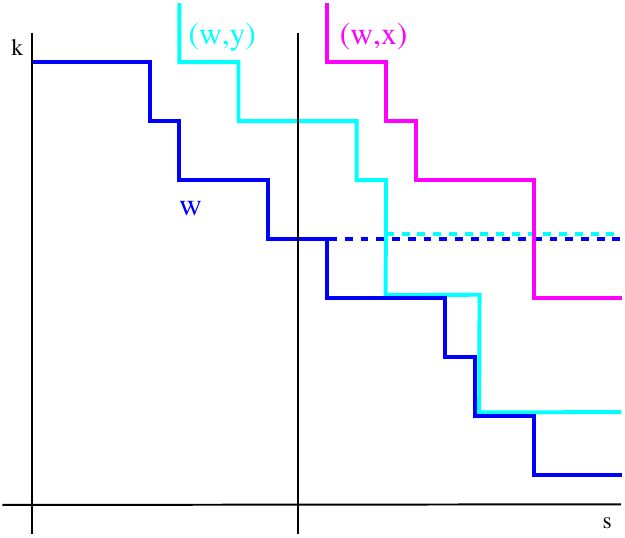}
  \caption{The $(w,t)$-pruning, where $t$ is the vertical line, removes the corners of $w$'s staircase right of $t$ (dashed), and the edge $(w,x)$ because it lies entirely to the right of $t$. Edges that start earlier, such as $(w,y)$, are not removed, but their staircase might simplify (dashed).}
  \label{fig:dominated_staircase_change}
\end{figure}

The idea is that beyond scale $s_0$, we can remove the dominated vertex $w$ from
$G(s,k)$. However, as removing a vertex breaks the bifiltration property, we keep $w$, but we \emph{prune} its staircase, and discard incident edges of weight greater than $s_0$. See Figure~\ref{fig:dominated_staircase_change}.

\begin{definition}
The \deff{$(w,s)$-pruning}, denoted $G|_{w,s}$, of a staircase graph $G$ given a vertex $w$ of $G$ and a scale $s\in\R$ is the staircase graph obtained from $G$ by removing all corners $(r, k)$ of $w$'s staircase with $r > s$, and removing all edges $(w, z)$ with weight $> s$.
\end{definition}

If $w$ is dominated in $G$ from $s$ on, the bifiltrations of $G$ and the pruned $G|_{w,s}$ are equivalent
(this can be proved by adapting the results below).
A natural strategy would hence be to identify a vertex $w$ that is dominated
early, prune it, and repeat on the pruned graph. More efficiently, we
 iteratively prune vertices based on
domination in the original graph $G$:

For $G$, compute a list of triples $(x,y,s)$ such that $x$ dominates $y$ from $s$ on, sorted by increasing $s$-values (see below about how this is done). Then, maintain an initially empty set of dominated vertices and traverse the list of triples. Whenever encountering a triple $(x,y,s)$ where neither $x$ nor $y$ is in the set of dominated vertices, simplify $G$ by taking its pruning $G\gets G|_{y,s}$, and add $y$ to the set of dominated vertices.

Finding all domination triples can be done with a single pass through all edges of $G$ in decreasing order. We describe the idea for a single pair $(x,y)$ of vertices. If $N_G(y)\not\subseteq N_G(x)$, then $x$ does not dominate $y$ at $\infty$, so there is no triple $(x,y,\cdot)$. Otherwise, we go from $\infty$ to $0$ and find the first obstruction for $x$ dominating $y$. There are two cases: if the edge $(x,y)$ has weight $s_0$, then $x$ clearly cannot dominate $y$ before $s_0$. The other case is that an edge $(x,z)$ has weight $s_0$, and $(y,z)$ has weight $s_1<s_0$. In this case, in the range $[s_1,s_0)$, $y$ has neighbor $z$ but $x$ does not, implying that $x$ does not dominate $y$.

For each of these triples, we also need to check that the domain of $y$ is
contained in the domain of $x$ for
all scales greater than $s$. In the case of degree-Rips this is already
satisfied by the inclusion of neighborhoods ensured above.

We let $(x_1,y_1,s_1),\ldots,(x_m,y_m,s_m)$ denote the triples that the algorithm
used for pruning, and $G' := G|_{y_1,s_1}\cdots|_{y_m,s_m}$
denote the resulting graph after these prunings. The equivalence of the bifiltrations of $G'$ and $G$ does not follow immediately
because domination triples are determined using $G$, but
domination is not preserved after pruning (and we do not want to recompute domination triples
for efficiency). Nevertheless, we can still show the following.

\begin{theorem}\label{thm:equivalent_after_pruning}
Let $G$ be a staircase graph with vertex set $X$. Let $(x_1, y_1, s_1), \dots, (x_m, y_m, s_m)$ be triples in increasing order of
$s$-value such that each $x_i$ dominates $y_i$ from $s_i$ on in $G$, $x_i
\neq y_j$ for all $j < i$, and such that $s_0 \leq s_1$ for some grade $(s_0, k_0)$ such
that the vertex set of $G(s_0, k_0)$ is $X$. Then after applying all $(y_i,
s_i)$-prunings
successively to $G$, the obtained staircase bifiltration of $G' = G|_{y_1,s_1}\cdots|_{y_m,s_m}$ and that of $G$ are
equivalent.
\end{theorem}

The rest of this subsection is dedicated to proving the theorem, from which the correctness of the algorithm follows.
Fix a grade $(r,k)$. For notational convenience,
we will write $\mathcal{G}(r,k)$ for the clique complex of $G(r,k)$,
and similarly for $G'$.
It is sufficient to argue that for every bigrade $(r,k)$, the inclusion
$\mathcal{G'}(r,k)\hookrightarrow \mathcal{G}(r,k)$ is a homotopy equivalence.

For that, we introduce a third graph $H(r,k)$
where dominated vertices are removed completely, rather than being pruned in the bifiltration (compare our intuition after Definition~\ref{def:domination_new}).
Formally, let $q$ be the largest index such that $s_q\leq r$, and let $H(r,k)$ be
the subgraph of $G(r,k)$ induced by $X-\{y_1,\ldots,y_q\}$.
Note that $H(r,k)$ is a subgraph of $G'(r,k)$ because
$G(r,k)$ and $G'(r,k)$ differ only in vertices among $\{y_1,\ldots,y_q\}$ or edges incident to them.

Recall that the $H(r,k)$ do not yield a bifiltration because vertices disappear
when $r$ increases. Nevertheless,
we show in the lemma below that both $\mathcal{G}(r,k)$ and $\mathcal{G'}(r,k)$ collapse to $\mathcal{H}(r,k)$ (the clique complex of $H(r,k)$).
Consequently, in the sequence of inclusions, $\mathcal{H}(r,k)\hookrightarrow \mathcal{G}'(r,k)
\hookrightarrow \mathcal{G}(r,k)$, the first arrow and the composite induce a
homotopy equivalence. By the two-out-of-three property, the inclusion $\mathcal{G}'(r,k)\hookrightarrow \mathcal{G}(r,k)$
also induces a homotopy equivalence, proving the theorem. The proof of the lemma can be found in~\cref{sec:details_domination}.

\begin{restatable}{lemma}{doublecollapse}\label{lem:double_collapse}
  For any grade $(r,k)$, both $\mathcal{G}(r,k)$ and $\mathcal{G}'(r,k)$
  collapse to $\mathcal{H}(r,k)$.
\end{restatable}

\subsection{Edge domination}\label{ssec:edge_domination}

The following concept is adapted from~\cite{alonsoFiltrationDominationBifilteredGraphs2023}.

\begin{figure}
  \centering
  \includegraphics[width=6cm]{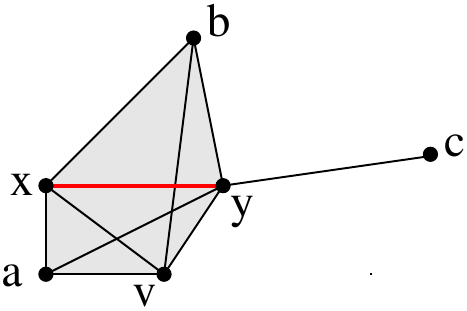}
  \caption{Vertex $v$ dominates the edge $(x, y)$ as it is connected to $a$ and $b$. In the clique complex, we can collapse $\{v,x,y,a\}$ and $\{v,x,y,b\}$ with the free faces $\{x,y,a\}$ and $\{x,y,b\}$ and finally collapse the triangle $\{v,x,y\}$ with the edge $\{x,y\}$, removing the edge and all its cofaces.}
  \label{fig:edge_domination}
\end{figure}

\begin{definition}\label{def:edge_domination}
  Let $G$ be a graph with edge $e=(x,y)$ and vertex $v$ with $v\notin\{x,y\}$. Then $v$ \emph{dominates} $e$ if $(v,x)$ and $(v,y)$ are edges in $G$ and furthermore, every $z\in N_G(x)\cap N_G(y)$ is also a neighbor of $v$.

  For a staircase graph $G$, we say that a vertex $v$ \emph{filtration-dominates} an edge $e$ if $v$ dominates $e$ in $G(s,k)$ for every $(s,k)$ in the domain of $e$.
\end{definition}
A dominated edge can be removed without changing the homotopy type of the clique
complex (illustrated in Figure~\ref{fig:edge_domination}). And the removal of a filtration-dominated edge from a staircase graph yields an equivalent staircase bifiltration.

A direct check whether $v$ filtration-dominates $e=(x,y)$ is expensive because,
in particular,
it involves computing an upper staircase for every common neighbor of $x$ and
$y$, and verifying that the staircase of $v$ is below. The following provides an easier check.

\begin{restatable}{proposition}{fastdominationcrit}
  \label{prop:fast_domination_crit}
  \label{prop:fdc}
  Let $G$ be a staircase graph, $e=(x,y)$ an edge of $G$, and $v\notin\{x,y\}$ a vertex of $G$. Then $v$ filtration-dominates $e$ if
  \begin{enumerate}
  \item the domain of $e$ is contained in the domain of $v$,
  \item the edges $(v,x)$ and $(v,y)$ are in $G$ and their weights are at most the weight of~$e$, and
  \item for every $z\in (N_G(x)\cap N_G(y))\setminus\{x,y,v\}$, we have that $(v,z)\in G$ and $d(v,z)$ is at most the maximum of $d(x,z),d(y,z),d(x,y)$, where $d$ denotes the weight of an edge.
  \end{enumerate}

  Moreover, if all vertices of $G$ are present at some grade $(s_*,k_*)$, where $s_*$ is the minimum edge weight of $G$, then these conditions are also necessary.
\end{restatable}
The proof is in Appendix~\ref{sec:details_domination}.
Note that the degree-Rips bifiltration satisfies the additional condition with $k_*=1$,
because all vertices are already present at $(0,1)$.

As a consequence, only one inequality needs to be checked for every neighbor in the third condition, instead of a comparison of staircases.
This suggests the following algorithm to remove filtration-dominated edges. Traverse the vertices of $G$ in arbitrary order. For vertex $v$, traverse all edges of $G$ by descending weights. If $e$ and $v$ satisfy the conditions of Proposition~\ref{prop:fast_domination_crit}, delete $e$ from $G$ (and continue using the updated~$G$).

\subsection{Removing edge upsets}\label{ssec:upset_removal}
We introduce a refined, partial domination concept for edges. Recall that the \emph{upset} of $(s,k)\in\R^2$ is $\{(s',k')\mid s'\geq s, k'\leq k\}$. Assume now that $g=(s,k)$ is a corner of a staircase of an edge $e$ in the graph $G$, and that a vertex $v$ dominates $e$ at every grade in the upset. The idea is to simplify the staircase of $e$ by removing $g$ without changing the topology.

However, simplifying an edge staircase does not fit into the framework of Definition~\ref{def:staircase-bifiltration}, as the edge staircase is not determined by the vertex staircases anymore. We therefore slightly adapt the model, by decorating vertices and edges with staircases, with the constraint that the staircase of an edge does not lie below the staircase of its two endpoints. This data still gives rise to a bifiltration of the clique complex by taking the upper staircase of facets for all cliques of size $\geq 3$. Our algorithmic idea then translates into the following statement.

\begin{proposition}
  Let $G$ be a staircase graph with vertex and edge staircases, $e$ be an edge of $G$, and $g$ be a corner on its staircase. Assume that there is a vertex that dominates $e$ at every grade in the upset of $g$. Let $G'$ be the graph obtained from $G$ by removing $g$ from the staircase of $e$. Then, the staircase bifiltrations of $G$ and $G'$ are equivalent.
\end{proposition}
We suggest the following algorithm to check whether a corner $g$ on the staircase of $e=(u,v)$ is dominated. First store the common neighbors of $u$ and $v$ in $G$ in a set. Those neighbors $z$ for which $(u,z)$ and $(v,z)$ both exist at grade $g$ are stored in a set of dominator candidates.

For every common neighbor $z$ of $u$ and $v$, we compute the upper staircase of $(u,z)$ and $(v,z)$ intersected with the upset of $g$. The result is another staircase with corners $g_1,\ldots,g_\ell$. For each $g_i$ and each dominator candidate $c\neq z$, we check whether the edge $(c,z)$ is present at $g_i$. If not, $c$ does not dominate $e$ and is removed from the dominator candidates. If the candidate set is empty, $e$ is not dominated in the upset of $g$. Vice versa, if a candidate passes all these tests, it dominates $e$ in the upset.

We apply this method to all corners of all edges in decreasing order, removing a corner $g$ from the edge's staircase if it is dominated and continuing with the simplified staircase.

\section{Approximate methods: sparsification via pruning}\label{sec:approximations}
We can achieve even smaller bifiltrations if we allow for approximate models.
Recalling the notion of weak equivalence given in~\cref{sec:domination}, we say that two bifiltrations $(F(r,k))$ and $(G(r,k))$ are \deff{$(1+\epsilon)$-approximated} if there exist bifiltrations $F'$ and $G'$ such that $F'\simeq F$, $G'\simeq G$ and for every $r\geq 0$ and $k\in\R$,
\begin{equation*}
  F'(r, k) \subset G'((1+\epsilon)r, k) \text{ and } G'(r, k) \subset F'((1+\epsilon)r, k).
\end{equation*}
This is a particular case of (multiplicative) \deff{homotopy interleaving}; see~\cite{blumbergUniversalityHomotopyInterleaving2023}.

In this section, we introduce the \deff{sparse degree-Rips
  bifiltration}, which $(1 + \epsilon)$-approximates the degree-Rips
bifiltration, for a fixed $\epsilon\in (0, 1)$.
This approximation combines the pruning theory of the previous section with elements of the sparsification of the Vietoris-Rips filtration by Sheehy~\cite{sheehyLinearsizeApproximationsVietoris2013} and by Cavanna, Jahanseir, and Sheehy~\cite{cavannaGeometricPerspectiveSparse2015}.

In fact, as a consequence of the pruning, the sparse degree-Rips bifiltration is a staircase bifiltration, in
contrast with previous sparsifications following the ideas
of~\cite{sheehyLinearsizeApproximationsVietoris2013,cavannaGeometricPerspectiveSparse2015}.

We show that this sparse bifiltration has size $O(n)$ when $X$ is of fixed bounded
\deff{doubling dimension}. 
By the \emph{size} of this bifiltration
we mean the accumulated size of all staircases over all simplices of the
underlying simplicial complex.
The doubling dimension of a metric space $X$ is the
smallest real number $\rho$ such that any metric ball of radius $r$ in $X$ can
be covered by at most $2^\rho$ balls of radius
$r/2$~\cite{guptaBoundedGeometriesFractals2003}. It can be seen that $\R^d$ has
doubling dimension $O(d)$.

Moreover, the sparse degree-Rips bifiltration can be computed in $O(n\log\Delta)$ time, where $\Delta$ is the \deff{spread}, which is the ratio
between the largest and smallest pairwise distances in $X$, and for fixed
bounded doubling dimension of $X$.

We remark that a different sparsification has been obtained in parallel and
independently by Chubet, Raghvendra, and Sheehy~\cite{chubetCombinatorialSparsificationVietorisRips2026}. The methods here are different (relying on the pruning above) and we give complete size bounds.

\subsection{Definition and size}

\subparagraph{Greedy permutation and projection map.} In the line of the sparse constructions following
Sheehy~\cite{sheehyLinearsizeApproximationsVietoris2013}, we use a \deff{greedy
permutation} of $X$: an ordering $x_1, \dots, x_n$ of the points such that for
all $i\in \Set{2,\dots, n}$ the point $x_i$ maximizes the distance to the
previous points, that is,
\begin{equation*}
  \min_{1\leq j < i}d(x_i, x_j) = \max_{x\in X} \min_{1\leq j < i}d(x, x_j).
\end{equation*}
The \deff{insertion time} of $x_i\in X$ is $\ins(x_i)\coloneqq \min_{1\leq j < i}d(x_i, x_j)$, with $\ins(x_1) = \infty$.

\subparagraph{Underlying graph.} Like degree-Rips, the sparse degree-Rips
bifiltration, which we denote $\SDR$, introduced here is a staircase
bifiltration, and, as such, to define it we specify the underlying graph and the vertex staircases. We start with the underlying graph.

Recall that $x,y\in X$ share an edge in degree-Rips if $d(x, y)\leq 2 r$. In parallel, for the sparsification here we will use a \deff{radius function} $\rho_x$ for each point $x\in X$ defined as follows,
\begin{equation}
  \rho_x(r) \coloneqq
  \begin{cases}
    r, & \text{if $r\leq \frac{1+\epsilon}{\epsilon}$}\ins(x),\\
    \frac{1+\epsilon}{\epsilon}\ins(x), & \text{otherwise}.\\
  \end{cases}
\end{equation}
Then the underlying graph $G_r$ of $\SDR$ at scale $r$ has vertex set $X$ and an edge between $x,y\in X$ if and only if
\begin{equation}\label{eq:sparse_graph_def}
d(x, y) \leq \rho_x(r) + \rho_y(r) \quad\text{and}\quad d(x, y) \leq \frac{2(1+\epsilon)^2}{\epsilon}\min(\ins(x), \ins(y)).
\end{equation}
Note that, ignoring the second condition and setting $\rho(r) = r$, we would
obtain the Rips graph. In fact, for small $r$, the graph $G_r$ is equal to the
Rips graph. As the scale $r$ increases, $G_r$ is a subgraph of the Rips graph,
where edges appear for greater values of $r$. Finally, by the second condition, if the distance $d(x,y)$ is large relative to the insertion time of $x$ or $y$, then
$x$ and $y$ never share an edge, which is what ultimately leads to the sparsification.

The scale of appearance, or weight, $w(x,y)$ of an edge is the least $r$ satisfying the first inequality in~\eqref{eq:sparse_graph_def}.
Writing $A=\frac{1+\epsilon}{\epsilon}\min(\ins(x),\ins(y))$ and by the definition of $\rho_x$, it equals $\max\{d(x,y)/2,\ d(x,y)-A\}$, so the second inequality, $d(x,y)\leq 2(1+\epsilon)A$, is equivalent to
\begin{equation}\label{eq:sparse_edge_weight}
  w(x,y)\leq (1+2\epsilon)A=\frac{(1+\epsilon)(1+2\epsilon)}{\epsilon}\min(\ins(x),\ins(y)).
\end{equation}

\subparagraph{Vertex staircases.} It remains to define the vertex staircases, and for that, we specify the corners for each vertex $x\in X$. Recall that for Rips we had the number of \emph{neighbors}: we say that $y$ is a \deff{neighbor} of $x$ at scale $r$ if $d(x, y) \leq 2r$. And so the staircase of a vertex $x\in X$ includes the grade $(r,k)$ if and only if the number of neighbors of $x$ at scale $r$ is at least $k$.

For a fixed greedy permutation of $X$, we define a
\deff{projection map} as follows (see~\cite{buchetEfficientRobustPersistent2016} for an
analogous definition),
\begin{equation*}
  \pi(x, r) \coloneqq
  \begin{cases}
    x, & \text{if $r < \frac{(1+\epsilon)^2}{\epsilon}\ins(x)$},\\
    \argmin_{z} d(z, x), & \text{where $z$ is such that $r < \frac{1+\epsilon}{\epsilon}\ins(z)$, otherwise}.
  \end{cases}
\end{equation*}
We break ties by the order of the greedy permutation.

We say that $y$ is a \deff{sparse neighbor} of $x$ at scale $r$ if
$x = \pi(y,s)$ or $\{x,\pi(y,s)\}$ is an edge in $G_s$ for some $s \leq \min(r,
\frac{1+\epsilon}{\epsilon}\ins(x))$. Thus, the staircase of a vertex $x\in X$ includes the grade $(r,k)$ if and only if the number of \emph{sparse} neighbors of $x$ at scale $r$ is at least $k$.
Note that if $y$ is a sparse neighbor of $x$ at scale $r$, it remains so for every scale $r'\geq r$.

\subparagraph{Size.}

For fixed $\epsilon$ and bounded doubling dimension, the size of the bifiltration is linear, as in the following two
theorems, proved in~\cref{sec:appendix_sparse}
by packing arguments in the spirit
of~\cite{cavannaGeometricPerspectiveSparse2015}.

\begin{restatable}{theorem}{sizecliques}\label{thm:size_cliques}
For any $r$, the underlying graph $G_r$ of $\SDR(r, 1)$ has $O(n)$ cliques.
\end{restatable}

\begin{restatable}{theorem}{sizegrades}\label{thm:size_grades}
The staircases of all simplices in the bifiltration have $O(n)$ corners altogether.
\end{restatable}

\subsection{Approximation}

We now establish that the sparse degree-Rips bifiltration $\SDR$ approximates degree-Rips.

\begin{theorem}\label{thm:approx}
  There exist bifiltrations $\CUDR$ and $\CDR$ such that $\SDR\simeq \CUDR$ and $\DR\simeq\CDR$ and,
  for all $r\geq 0$ and $k\in\R$, $\CUDR(r, k) \subset \CDR((1+\epsilon)r, k)$ and $\CDR(r, k)\subset \CUDR((1+\epsilon)r, k)$.
\end{theorem}

We prove this theorem in the rest of the section. There are two main
ingredients: the intermediate bifiltrations $\CUDR$ and $\CDR$
following the geometric construction of Cavanna, Jahanseir and
Sheehy~\cite{cavannaGeometricPerspectiveSparse2015} for Vietoris-Rips, and a
pruning of $N(\CUDR)$ as in~\cref{sec:domination}, which gives the
equivalence to the sparse degree-Rips bifiltration $\SDR$.

\subparagraph{Intermediate bifiltrations.}
The geometric sparsification of Cavanna, Jahanseir and Sheehy~\cite{cavannaGeometricPerspectiveSparse2015} begins by interpreting the Vietoris-Rips complex as a nerve in $\R^{n}$. Equipping $\R^n$ with the $l_\infty$ norm, we can embed any finite metric space $X$ of $n$ points in $(\R^n, l_\infty)$ by ordering the points $x_1,\dots, x_n\in \R^n$ and taking $x\mapsto (d(x, x_1), \dots, d(x, x_n))$, see~\cite[Example 3.5.3]{buragoCourseMetricGeometry2001}.

We now describe the degree-Rips bifiltration as a nerve. We say that $y$ is a \deff{neighbor} of $x$ at scale $r$ if $d(x, y) \leq 2r$, or, equivalently, $B(x, r)\cap B(y, r)\neq\varnothing$ in $(\R^n, l_\infty)$. We define
\begin{equation*}
  \CDR(r,k) \coloneqq \bigcup_{x \textrm{ has at least $k$ neighbors at scale $r$}} B(x, r).
\end{equation*}
The balls $B(x, r)$ for those $x$ with $k$ neighbors at scale $r$ cover $\CDR(r, k)$, and the nerve of this cover is precisely $\DR(r,k)$. A functorial version of the nerve
theorem~\cite[Theorem B]{bauerUnifiedViewFunctorial2023} establishes a weak
equivalence between the bifiltrations $\DR$ and $\CDR$.

Turning to $\CUDR$, we replace the use of neighbors above by the sparse neighbors, and the radius $r$ by the radius function $\rho_x(r)$ of each point,
\begin{equation*}
  \CUDR(r,k) \coloneqq \bigcup_{x \textrm{ has at least $k$ sparse neighbors at scale $r$}} B(x, \rho_x(r)).
\end{equation*}
Since the number of sparse neighbors of $x$ can only increase as $r$ increases, and the radius function is non-decreasing, the $\CUDR(r,k)$ assemble into a bifiltration.

In addition, these two bifiltrations $\CUDR$ and $\CDR$ approximate each other:
\begin{restatable}{lemma}{sparsefilt}\label{lem:sparse_filt}
  For all $r\geq 0$ and $k\in\R$, we have $\CUDR(r, k) \subset \CDR((1+\epsilon)r, k)$ and $\CDR(r, k)\subset \CUDR((1+\epsilon)r, k)$.
\end{restatable}
This establishes the second part of the theorem, and it remains to
show that $\CUDR\simeq\SDR$.

\subparagraph{Pruning a sparsification.}

We can obtain $\SDR$ by pruning the nerve of the cover of $\CUDR$ given by the
balls $B(x, \rho_x(r))$ where $x$ has at least $k$ sparse neighbors. This nerve is
\begin{align*}
  N(\CUDR(r,k)) \coloneqq \{\sigma \subset X |& \text{all $x\in \sigma$ have $\geq k$ sparse neighbors at scale $r$ and} \\ & d(x, y) \leq \rho_x(r) + \rho_y(r) \text{ for all $x,y\in\sigma$}\}.
\end{align*}
Thus, the difference between the nerve $N(\CUDR)$ and $\SDR$ is that in $\SDR$
a vertex $x$ does not get further incident edges after
$\frac{(1+\epsilon)(1+2\epsilon)}{\epsilon}\ins(x)$, as in~\eqref{eq:sparse_edge_weight}. This difference can be overcome by pruning $N(\CUDR)$, as in the following lemma whose proof is in~\cref{sec:appendix_sparse}.

\begin{restatable}{lemma}{sparsepruning}\label{lem:sparse_pruning}
Each $x_i\in X$ with $\ins(x_i) < \infty$ is dominated by $y_i \coloneqq \pi(x_i,
s_i)$ from $s_i$ on, where $s_i \coloneqq
\frac{(1+\epsilon)(1+2\epsilon)}{\epsilon}\ins(x_i)$.
\end{restatable}

Then, ordering all triples $(y_i, x_i, s_i)$ as in the lemma by increasing insertion time of $x_i$, they all satisfy the conditions of~\cref{thm:equivalent_after_pruning}.
Thus, applying~\cref{thm:equivalent_after_pruning} to $N(\CUDR)$ yields the
desired equivalence between $N(\CUDR)$ and $\SDR$. Indeed, we prune
those edges incident to $x$ of weight greater than
$\frac{(1+\epsilon)(1+2\epsilon)}{\epsilon}\ins(x)$, and the staircases stay the
same since every sparse neighbor has a witness at scale at most
$\frac{1+\epsilon}{\epsilon}\ins(x)$. This proves the theorem.

\subsection{Computation}
We compute the sparse degree-Rips bifiltration
$\SDR$ by computing the staircases and the edges. First, we need a greedy permutation, which can be computed in
$O(n\log\spread)$ for bounded doubling dimension, where $\spread$ is the spread, using Clarkson's
algorithm~\cite{clarksonNearestNeighborSearching2003,har-peledFastConstructionNets2006a}.

Once a greedy permutation has been computed, the edges of $\SDR$ can be computed
in linear time, by previous work on the sparse Vietoris-Rips
filtration~\cite[Theorem 9]{cavannaGeometricPerspectiveSparse2015}.

To compute the vertex staircases, recall that a corner $(r, k)$ in the vertex
staircase of $x$ corresponds to points $y$ such that $r\leq \frac{1+\epsilon}{\epsilon}\ins(x)$ is the minimum scale with
$\pi(y, r)\in N_{G_r}(x)$, where $N_{G_r}(x)$ is the closed neighborhood defined above.
This can happen for two reasons. The first is the \deff{appearance of an edge} $(x,z)$ at scale $r$, where $z = \pi(y, r)\neq x$:
that is, $r$ is the minimum scale such that $z\in N_{G_r}(x)$. The second is a \deff{proximity change} of $y$ to some $z\in N_{G_r}(x)$ at scale $r$:
that is, $\pi(y, r) = z$ and $\pi(y, s)\neq z$ for all $s < r$.

This suggests the following algorithm: we iterate over all edge appearances and
proximity changes in increasing order of scale, updating the vertex
staircases as we go along. The details can be found
in~\cref{sec:appendix_computation}:

\begin{restatable}{lemma}{sparsecomputation}\label{lem:sparse_computation}
  For fixed $\epsilon$ and bounded doubling dimension, the staircases of $\SDR$ can be computed in $O(n\log\spread)$ time.
\end{restatable}

\section{Experimental evaluation}
\label{sec:experiments}
We implemented our optimizations in the software library
\textsc{deg-rips}\footnote{\url{https://bitbucket.org/mkerber/deg_rips}}.
All further material to reproduce our benchmark results
is available upon request.
The computation of the greedy
permutation has been adapted from \textsc{Gudhi}~\cite{gudhi:RipsComplex}.
We note that the implementation can be optimized further: it visits the whole adjacency list when computing the sparse edges.

The input for \textsc{deg-rips} is a point cloud or a distance matrix.
The output is a list of simplices, each specifying its staircase (a list of grades) and the indices of its boundary facets.

To test our implementation, we generated (noisy) point samples of the swiss roll in $\R^3$, the 2-dimensional torus embedded in $\R^5$, and the 7-dimensional cube
using the python library \textsc{tadasets}. Moreover, we tested with
distance matrices from the repository accompanying~\cite{roadmap}.
All experiments were performed on a workstation with an Intel Xeon E5-1650 v3 CPU (6 cores, 12 threads, 3.5GHz) and 64 GB RAM, running Ubuntu 16.04.5.

\subparagraph{Performance.}
The domination techniques presented in Section~\ref{sec:domination} generally
lead to an immense reduction in both the size of the output complex and its
computation time; the compression ratio is typically a factor of 100 or more.
We present some sample results in Table~\ref{tbl:compare_variants_summary}.
Additionally enabling the approximation technique from
Section~\ref{sec:approximations} often leads to a further reduction in size and
time and allows us to push the computational limits to thousands of points for
some instances.  We observe that the success of the approximation techniques
varies depending on the data sets and seems to depend on the intrinsic dimension
of the input.
This is expected, as the guarantees of the approximation
approach depend on the doubling dimension of the underlying metric space.
We also point out that our techniques yield clear improvements if a maximum scale is specified (as in Figure~\ref{fig:scale_restrict}).

\begin{table}
  \includegraphics[width=\textwidth]{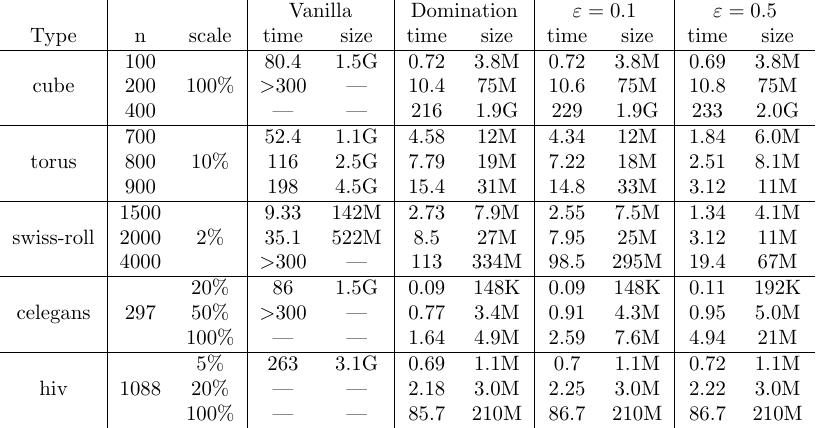}
  \caption{Summary of running times and sizes of the output bifiltration.
    From left to right: Type of input instance, number of points, max-scale
    ($p\%$ means that the maximal scale was chosen so that exactly $p\%$ of
    all edges were considered), time and size of the vanilla implementation
    (with no optimization included), time and size of the variant with all
    optimizations from Section~\ref{sec:domination} included, time and size
    when additionally using the technique of Section~\ref{sec:approximations}
    for $\eps=0.1$ and $\eps=0.5$ respectively. The bifiltration is computed
    up to dimension $3$. All running times are in seconds, ``K'', ``M'' and
    ``G'' stand for kilobyte, megabyte, gigabyte, respectively. A timeout
    of 5 minutes was set per instance.}
  \label{tbl:compare_variants_summary}
\end{table}

We observed that the upset removal procedure from Section~\ref{ssec:upset_removal} is the most expensive technique that we employ and often,
disabling it leads to a better running time to generate the bifiltration. However, enabling upset removals leads to a significant reduction in the size
of the bifiltration. Computing this bifiltration is typically only the first step in the
2-parameter persistence pipeline and a larger complex causes slow-downs in subsequent steps. We demonstrate this by computing a free implicit representation
(firep) from the degree-Rips bifiltration using an algorithm by Chachólski, Scolamiero and Vaccarino~\cite{swedish},
and computing a minimal presentation from the firep using \textsc{mpfree}. As seen in Table~\ref{tbl:pipeline}, the initial time
to remove upsets typically pays off in these steps.

\begin{table}
  \includegraphics[width=\textwidth]{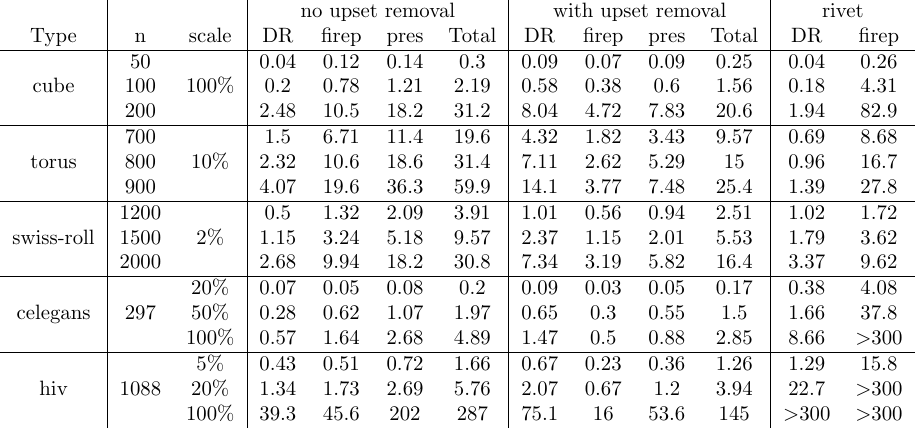}
  \caption{Runtime comparison to compute the degree-Rips bifiltration (DR), the free implicit representation (firep) and the minimal presentation (pres) in homology dimension $1$ in sequence without and with using the upset removal
    procedure from Section~\ref{ssec:upset_removal}.
    Because $H_1$ was computed, the degree-Rips bifiltration is computed up to $2$-simplices here.
    On the right, as comparison, the runtimes of
    the \textsc{rivet} library for the same task (without writing an output file). \textsc{rivet} can
    also compute the minimal presentation from the firep, but that algorithm timed out for almost
    every input instance, so we do not list it. All times are in seconds. We used a timeout of
    $5$ minutes.}
  \label{tbl:pipeline}
\end{table}

Our overall good performance comes from combining all our domination and sparsification techniques.
We detail in Table~\ref{tbl:compare_variants_times}
and Table~\ref{tbl:compare_variants_sizes} in Appendix~\ref{app:experimental_details} the effect of every optimization technique and show that each contributes to the success of
our approach.

\subparagraph{Comparison with other software.}
The \textsc{rivet} library can also compute degree-Rips bifiltrations;
in fact, it implements the full pipeline mentioned above, computing
a firep and a minimal presentation out of the bifiltration.
We compared our library with \textsc{rivet} and observed significant
speed-ups in the computation of the degree-Rips bifiltration
that resulted in much faster computations of firep and minimal
presentations as well (Table~\ref{tbl:pipeline} (right)).

The \textsc{multipers} library provides a method to compute the Hilbert function
of a degree-Rips bifiltration snapped to a fixed resolution, similar to
what we display in Figure~\ref{fig:three_annulus}.
We observed that for larger point clouds, our pipeline
scales slightly better than the \textsc{multipers} implementation
which is based on parallel processing of $1$-parameter slices.

\section{Conclusion}
We have introduced techniques to compute the degree-Rips
bifiltration for hundreds and thousands of points, depending on the dataset. Collapses and prunings are useful in every
case, while the sparsification pushes the computational limits further in low
dimensions.

We remark that the sparsification result and techniques (including the use of prunings) can be adapted to the
related degree-\v{C}ech bifiltration, which uses \v{C}ech complexes instead of
Vietoris-Rips.  Although the algorithms exploit that the Vietoris-Rips complexes
are determined by their underlying graph, most of the concepts here also apply
to degree-\v{C}ech and the core bifiltration~\cite{blaserCoreBifiltration2025a}.
We therefore believe that our techniques can significantly improve computational
tasks for $2$-parameter persistence.

\bibliographystyle{plainurl}
\bibliography{refs}

\section*{AI Statement}

This paper is the result of a long-term collaboration between the authors, and
its conception and main ideas are human. In the late stages of the project, AI
tools were used to look for errors, to help fix them, and to help with general
proofreading and editing.

\begin{appendix}

\section{Missing proofs in Section~\ref{sec:domination}}
\label{sec:details_domination}

\restatelink{fastdominationcrit}

\begin{proof}
For sufficiency, let $(s,k)$ be a grade in the domain of $e=(x,y)$. By the first condition, $v$ is in $G(s,k)$. By the second condition, the edges $(v,x)$ and $(v,y)$ are also in $G(s, k)$ because their weights are at most $d(x,y)\leq s$.

Let $z\notin\{x,y,v\}$ be a neighbor of both $x$ and $y$ in $G(s,k)$. The edges $(x, y)$, $(x, z)$ and $(y, z)$ are all in $G(s,k)$, so their weights are at most $s$. By the third condition, $(v, z)$ also has weight at most $s$. Both $v$ and $z$ are in $G(s, k)$, therefore $(v, z)$ is in $G(s, k)$. Thus $v$ dominates $e$ at $(s,k)$, which was an arbitrary grade in the domain of $e$.

For necessity, suppose that all vertices are present at $(s_*, k_*)$, and that $v$ filtration-dominates $e$. It follows that at order $k_*$ every edge is present at its weight.
\begin{enumerate}
\item If there is a grade $(s,k)$ in the domain of $e$ that is not in the domain of $v$ then we have the contradiction that $v$ cannot dominate $e$.
\item At grade $(d(x,y),k_*)$ both endpoints $x, y$ are present, so the edge $e$ is present. By the domination condition, both edges $(v,x)$ and $(v,y)$ are also present, so their weights are at most $d(x,y)$.
\item Let $z\notin\{x,y,v\}$ be a neighbor of $x$ and $y$ in $G$, and let $s_0$ be the maximum of $d(x,z)$, $d(y,z)$, and $d(x,y)$. At $(s_0,k_*)$, the edge $e$ is present and $z$ is a neighbor of $x$ and $y$. By the domination condition, the edge $(v,z)$ is also present, and thus its weight is at most $s_0$.
\end{enumerate}

\end{proof}

\restatelink{doublecollapse}

\begin{proof}
We can assume that the $y_1,\ldots,y_m$ are all distinct.  Indeed, if there are duplicate vertices, we can just keep the earliest of such triples. Later prunings of the same vertex have no effect, so we are preserving $G'$ and $H(r,k)$ as well as the hypotheses of the theorem.

In $G(r,k)$ and $G'(r,k)$, we delete $y_1,\ldots,y_q$ one by one in
order, skipping a $y_i$ if it is not present. We show that each
vertex is dominated when it is deleted. \cref{lem:domination_collapse}
then yields the desired collapse.

Consider $G(r,k)$. Let $i\leq q$ be such that $y_i$ is present in
$G(r,k)$. Since $r\geq s_i$, the vertex $x_i$ dominates $y_i$ in $G(r,k)$.
The vertices deleted before $y_i$ are among $y_1,\ldots,y_{i-1}$, and by
assumption none of them is $x_i$. Deleting a vertex other than $x_i$ and $y_i$
preserves the inclusion of neighborhoods $N(y_i)\subseteq N(x_i)$. Thus, $y_i$ is dominated by $x_i$ in $G(r,k)-\{y_1,\ldots,y_{i-1}\}$, so~\cref{lem:domination_collapse} applies.

Now consider $G'(r,k)$. A pruning with scale greater than $r$ does not affect
the graph
at grade $(r,k)$. The other prunings only change the staircases of
$y_1,\ldots,y_q$ and remove edges incident to these vertices. Hence
$G'(r,k)-\{y_1,\ldots,y_q\}=H(r,k)$. It remains to show the following: if
$i\leq q$ and $y_i$ is present in $G'(r,k)$, then $x_i$ dominates $y_i$ in
$K\coloneqq G'(r,k)-\{y_1,\ldots,y_{i-1}\}$.

We use the following. A vertex $v\notin\{y_1,\ldots,y_{i-1}\}$ is
pruned at most once, and from at least $s_i$ on. Indeed, either
$v=y_i$, or $v=y_j$ with $j>i$ and $s_j\geq s_i$, or $v$ is never pruned.
Such a pruning keeps every corner of scale at most $s_i$ and every edge of
weight at most $s_i$. Consequently:
\begin{itemize}
\item[$(\ast)$] if $v\notin\{y_1,\ldots,y_{i-1}\}$ is in $G(s_i,k)$,
  then it is also in $G'(s_i,k)$. Also, an edge of $G$ with weight at most
  $s_i$ and endpoints not in $\{y_1,\ldots,y_{i-1}\}$ is also an edge
  of $G'$.
\end{itemize}

We first show that $x_i$ and $(x_i,y_i)$ are in $K$. After its pruning from
$s_i$ on, every corner of $y_i$ in $G'$ has scale at most $s_i$, and each of
these corners is also a corner of $y_i$ in $G$. There, $x_i$
dominates $y_i$, so $x_i$ is in $G(s_i,k)$ and the edge $(x_i,y_i)$
has weight at most $s_i$. By $(\ast)$, $x_i$ is in $G'(s_i,k)$, and thus
in $G'(r,k)$, and the edge $(x_i,y_i)$ is an edge of $G'$. Its weight is at
most $s_i\leq r$, so it lies in $G'(r,k)$. Since
$x_i\notin\{y_1,\ldots,y_{i-1}\}$, we conclude that both $x_i$ and $(x_i, y_i)$
are in $K$.

Next, let $z\notin\{x_i,y_i\}$ be a neighbor of $y_i$ in $K$. We claim that
$z$ is also a neighbor of $x_i$ in $K$. Indeed, the edge $(y_i,z)$ survived the
pruning of $y_i$ at $s_i$, so its weight is at most $s_i$. The vertex $z$
may not be in $G(s_i,k)$, so we use order $k_0$ instead. Since
$s_0\leq s_1\leq s_i$, all vertices are in $G(s_i,k_0)$, and so the
edge $(y_i,z)$ lies in $G(s_i,k_0)$. Since $x_i$ dominates $y_i$ in
$G(s_i,k_0)$, the edge $(x_i,z)$ also is in $G(s_i, k_0)$, so its weight is at most
$s_i$. Neither $x_i$ nor $z$ is in $\{y_1,\ldots,y_{i-1}\}$, so by $(\ast)$
the edge $(x_i,z)$ is an edge of $G'$. Both of its endpoints are in
$K$ and its weight is at most $s_i\leq r$, so it lies in $K$.

Together, we conclude that $N_K(y_i)\subseteq N_K(x_i)$, and thus $x_i$
dominates $y_i$ in $K$. We can then apply~\cref{lem:domination_collapse}, as
desired.
\end{proof}

\section{Missing proofs in~\cref{sec:approximations}}\label{sec:appendix_sparse}

Recall that the \deff{doubling dimension} of a metric space $X$ is the smallest real number $\rho$ such that any metric ball of radius $r$ in $X$ can be covered by at most $2^\rho$ balls of radius $r/2$.

We use multiple times the following property of a metric space $X$ of bounded doubling dimension $\rho$: if a subset $P\subset X$ is $r$-packed (that is, their distances are at least $r$) and contained in a ball of radius $C r$, then $|P| \leq (4C)^\rho$.

In the proofs below, as in previous sparsification results, we use the
packing and covering properties of the greedy permutation. In particular, given
a greedy permutation of $X$, the subset $P\subset X$ of all points $x$ such that
$\ins(x) \geq r$ is both $r$-packed and an $r$-covering, meaning that for every
point $y$ we have $\min_{p\in P}d(y, p)\leq r$. This has as an immediate
consequence the following lemma.
\begin{lemma}\label{lem:projection_covering}
  Given a greedy permutation of $X$ and the corresponding insertion times, for every $y\in X$ and $r\geq 0$, we have
  $d(y, \pi(y, r))\leq \frac{\epsilon}{1+\epsilon}r$.
\end{lemma}
\begin{proof}
  Let $z\coloneqq\pi(y,r)$. If $z = y$ there is nothing to prove. Otherwise, by the definition of $\pi(y, r)$, we have that
  $\ins(z) > \frac{\epsilon}{1+\epsilon}r$, and $z$ is the closest point to $y$
  among those points with such a bound on the insertion time.
  These points form a $\frac{\epsilon}{1+\epsilon}r$-covering, so
  $d(y, z) \leq \frac{\epsilon}{1+\epsilon}r$, as desired.
\end{proof}

\begin{lemma}[Covering Lemma]\label{lem:covering}
  Given a greedy permutation of $X$, the projection map has the following properties for every $x\in X$ and $r\geq 0$:
\begin{enumerate}
  \item\label{item:monotonicity} for all $r'\geq r$, we have $d(x,\pi(x,r'))+\rho_x(r)\leq\rho_{\pi(x,r')}(r')$,
  \item\label{item:sparse_cover} for all $r'\geq (1+\epsilon)r$, we have $d(x,\pi(x,r'))+r\leq\rho_{\pi(x,r')}(r')$, and
  \item\label{item:normal_cover} we have $d(x,\pi(x,r))+\rho_{\pi(x,r)}(r)\leq\frac{1+2\epsilon}{1+\epsilon}r$.
\end{enumerate}
\end{lemma}

\begin{proof}
Items~\ref{item:monotonicity} and~\ref{item:sparse_cover} are analogous to~\cite[Lemma 1]{cavannaGeometricPerspectiveSparse2015}.
We now prove~\ref{item:normal_cover}. Let $z\coloneqq\pi(x,r)$. By
\cref{lem:projection_covering} and because $\rho_z(r)\leq r$,
\begin{equation*}
  d(x,z)+\rho_z(r)\leq\frac{\epsilon}{1+\epsilon}r+r
  =\frac{1+2\epsilon}{1+\epsilon}r,
\end{equation*}
as desired.
\end{proof}

\restatelink{sizecliques}

\begin{proof}
Let $C$ be the cliques in the underlying graph $G_r$. Define a map $f\colon C\to
X$ that takes each clique $\sigma\in C$ to the point of minimal insertion time
in $\sigma$, breaking ties consistently.

All points in a clique $\sigma\in C$ satisfy $d(x, f(\sigma)) \leq
\frac{2(1+\epsilon)^2}{\epsilon}\ins(f(\sigma))$.
Moreover, by the definition of $f$, all these points have insertion time at
least $\ins(f(\sigma))$.

Now, taking the union $\bigcup_{\sigma\in f^{-1}(z)} \sigma$ of all points in
cliques mapped to a point $z$ under $f$, the previous argument shows that they are all
within $\frac{2(1+\epsilon)^2}{\epsilon}\ins(z)$ of $z$ and all have insertion time at least $\ins(z)$, which in turn implies that they are $\ins(z)$-packed. A
volume argument (under the bounded doubling dimension assumption) yields that
there are $O(1)$ points in such a union.
\end{proof}

We now proceed to prove~\cref{thm:size_grades}, but first we need the following
lemma.

\begin{lemma}\label{lem:maxscale}
For every simplex $\sigma$ in $\SDR$ with
$l\coloneqq \min_{x\in\sigma}\ins(x)<\infty$, every corner of its
staircase has scale at most $C_\epsilon l$,
where $C_\epsilon$ is a constant that only depends on $\epsilon$.
\end{lemma}
\begin{proof}
  Let $w\in\sigma$ with $\ins(w) = l$, and let $S$ be the sparse neighbors of
  $w$ at scale $\frac{1+\epsilon}{\epsilon}l$, which is the scale at which $w$
  stops getting new sparse neighbors. For every $y\in S$, we have
  \begin{equation*}
    d(w, y) \leq \left(2+\frac{\epsilon}{1+\epsilon}\right) \frac{1+\epsilon}{\epsilon}l =\frac{2+3\epsilon}{\epsilon}l.
  \end{equation*}
  Moreover, the second condition in the definition of
  $G_r$,~\cref{eq:sparse_graph_def}, gives $d(x, w) \leq
  \frac{2(1+\epsilon)^2}{\epsilon}l$ for every $x\in\sigma$.
  Hence, writing $C_\epsilon \coloneqq \frac{4(1+\epsilon)^2}{\epsilon}$, for every $x\in\sigma$ and $y\in S$,
  \begin{equation*}
     d(x,y)\leq \frac{2(1+\epsilon)^2+2+3\epsilon}{\epsilon}l
  \leq\frac{2C_\epsilon l}{1+\epsilon}.
  \end{equation*}

  By the triangle inequality, every edge of $\sigma$ has length at most
  $C_\epsilon l$, and thus they all appear by $C_\epsilon l$. So the first corner of $\sigma$ also appears by $C_\epsilon l$.

  Now, let $x\in \sigma$ such that $C_\epsilon l \leq
  \frac{1+\epsilon}{\epsilon}\ins(x)$. We claim the points of $S$ are sparse neighbors of $x$ at scale $C_\epsilon l$.
  Let $y\in S$ and write $z = \pi(y, C_\epsilon l)$.
  By item~\ref{item:sparse_cover} of~\cref{lem:covering},
  \begin{equation*}
    d(x, z) \leq d(x, y) + d(y, z) \leq \frac{C_\epsilon l}{1+\epsilon} +
    \rho_z(C_\epsilon l) \leq \rho_x(C_\epsilon l) + \rho_z(C_\epsilon l),
  \end{equation*}
  where, in addition, $\rho_x(C_\epsilon l) = C_\epsilon l$. Moreover, $\ins(x) \geq \frac{\epsilon}{1+\epsilon}C_\epsilon l$ and $\ins(z) > \frac{\epsilon}{(1+\epsilon)^2}C_\epsilon l$,
  so $d(x, z) \leq 2 C_\epsilon l < \frac{2(1+\epsilon)^2}{\epsilon}
  \min(\ins(x),\ins(z))$. We conclude that $z\in N_{G_{C_\epsilon l}}(x)$, which proves the claim.

  Finally, writing $R\coloneqq C_\epsilon l$, each $x\in\sigma$ with
  $\frac{1+\epsilon}{\epsilon}\ins(x) < R$ does not get new sparse neighbors
  after $R$. The vertex $w$ satisfies the same condition, and has exactly $|S|$
  sparse neighbors. So, if $k_0$ is the minimum of the counts of the sparse
  neighbors of the points in $\sigma$, we have that $k_0\leq |S|$. Moreover, by
  the claim above, every vertex $x\in\sigma$ with $\frac{1+\epsilon}{\epsilon}\ins(x)\geq R$ has at least
  $|S|$ sparse
  neighbors at scale $R$. Consequently, the minimum of the number of sparse neighbors
  over all vertices in $\sigma$ after scale $R$ is $k_0$. We conclude that the
  staircase of $\sigma$ has no corners after $R$.
\end{proof}

\restatelink{sizegrades}

\begin{proof}
We bound the number of all pairs $(\sigma, r)$ where $\sigma$ is a simplex in the
bifiltration and $r$ is the scale of a corner in the staircase of $\sigma$.

Such a corner can be present for three different reasons that we handle
separately in detail below. As an overview, these are the ``appearance'' of $\sigma$, or the different reasons that a point $y$ can become
a sparse neighbor of a point in $\sigma$, meaning that $r$ is the minimum scale
such that $x$ and $\pi(y,r)$ are joined by an edge in $G_r$, for some
$x\in\sigma$.

First, consider the case where $r$ is
the scale of the first corner, that is, $r$ is the minimum such that
$d(x,y)\leq \rho_x(r)+\rho_y(r)$ for all $x,y\in\sigma$. There is only one corner of this type per simplex, and there are $O(n)$ simplices, so $O(n)$
corners of this type in total.

For the two following cases, $(\sigma, r)$ is not the first corner, and, by~\cref{lem:maxscale}, every $a\in\sigma$ satisfies $\ins(a) \geq \beta r$, where $\beta \coloneqq \frac{1}{C_\epsilon}$ is a constant that depends only on $\epsilon$.

Second, $(\sigma,r)$ is such that $r$ is the minimum scale satisfying
\begin{equation*}
  d(x,z)\leq \rho_x(r)+\rho_z(r)
\end{equation*}
for some $x\in\sigma$ and $z\notin\sigma$---this corresponds to an edge
appearing in the bifiltration. Thus, we can define a map $\phi$ that
takes each $(\sigma, r)$ of this type to an edge $(x, z)$ as we have just
described. Now, let $e = (x, z)$ be an edge in the image of $\phi$, let $r$
be the minimum scale satisfying $d(x,z)\leq\rho_x(r)+\rho_z(r)$, and let
$(\sigma, r)$ be in the preimage of $e$. We have that every
point in $\sigma$ is within distance $2r$ of one of the endpoints of $e$.
By the bound on the insertion time above and the packing property of the greedy
permutation, $\sigma$ is $\beta r$-packed. In fact, this holds for the union of
all $\sigma$ in the preimage
of $e$, so by the doubling dimension property there are
$O(1)$ such points, and thus $O(n)$ corners of this type, because there are
$O(n)$ edges.

Third, $(\sigma, r)$ is such that $r$ is the scale at which, for some point $y\in X$,
$\pi(y, r)$ changes to $z$, where $z$ is a point with
$d(x,z)\leq\rho_x(s)+\rho_z(s)$, for some $x\in\sigma$ and $s\leq r$. By
$\pi(y, r)$ changing to $z$ we mean that $\pi(y, s)\neq z$ for all $s < r$ and
$\pi(y, r) = z$. Ordering the points in
$\Set{\pi(y, s)\given 0\leq s < r}$ by taking $\pi(y, s_1) < \pi(y, s_2)$ if
$s_1 < s_2$ (it is easy to check that this is well-defined), let $w$ be the maximum one. By the definition of $\pi(y, r)$, either
$w = y$, and thus $r = \frac{(1+\epsilon)^2}{\epsilon}\ins(y)$, or $w$ is a
point with $r = \frac{1+\epsilon}{\epsilon}\ins(w)$. In either case, because
$\pi(y, r) = z$ and applying~\cref{lem:projection_covering},
\begin{equation*}
d(y, w) \leq d(y, z) \leq \frac{\epsilon}{1+\epsilon}r \leq (1+\epsilon)\ins(w).
\end{equation*}
So, applying the triangle inequality, for any point $a\in\sigma$,
\begin{equation*}
d(a, w) \leq d(a, x) + d(x, z) + d(z, y) + d(y, w) \leq 2r + 2r + 2\frac{\epsilon}{1+\epsilon}r \leq \alpha \ins(w),
\end{equation*}
where $\alpha\coloneqq \frac{2(2+3\epsilon)(1+\epsilon)}{\epsilon}$. In addition, by the bound on the insertion time above and the two possible values of $r$, for any point $a\in\sigma$, we have that $\ins(a) \geq\beta r\geq\beta\frac{1+\epsilon}{\epsilon}\ins(w)$. Writing $\gamma\coloneqq\beta\frac{1+\epsilon}{\epsilon}$, by the packing property of the greedy permutation, the points in the union of all simplices mapped to $w$ are $\gamma\ins(w)$-packed.

We can
define a map $\psi$ that takes a $(\sigma, r)$ of this type to such a point
$w$. Now, fix a point $w$ in the image of $\psi$. By the discussion above, the
union of all simplices $\sigma$ in the preimage of $w$ is contained in
a ball of radius $\alpha \ins(w)$ and $\gamma\ins(w)$-packed, so by the bounded
doubling dimension assumption, there are $O(1)$ such points, and hence
$O(1)$ simplices. Moreover, a corner that maps to $w$ can only occur
at the two scales given above. Thus, only $O(1)$ corners can
be mapped to each $w$, yielding $O(n)$ corners of this type in total.

As we have seen, there are $O(n)$ corners of each of the three types, finishing the proof.
\end{proof}

\restatelink{sparsefilt}

\begin{proof}
To see that $\CUDR(r,k) \subset \CDR((1+\epsilon)r, k)$, note that
$B(x, \rho_x(r))\subset B(x, r)$, and, moreover, if
$\pi(y, s)\in N_{G_s}(x)$ for some $s\leq r$, then $d(x, y) \leq 2(1+\epsilon)s$. Indeed, by~\cref{lem:projection_covering},
\begin{equation*}
d(x, y) \leq d(x, \pi(y, s)) + d(\pi(y, s), y) \leq 2 s + \frac{\epsilon}{1+\epsilon}s \leq 2(1+\epsilon)s.
\end{equation*}
This implies that if $x$ has $k$ sparse neighbors by scale $r$ then it has at least $k$ neighbors by scale $(1+\epsilon)r$.

Finally, to see that $\CDR(r,k)\subset \CUDR((1+\epsilon)r, k)$, we let 
$r'\coloneqq (1+\epsilon)r$ and let $x'$ be a closest point to $x$ with $\ins(x')\geq\epsilon r$. We have $B(x, r)\subset B(x', r') = B(x', \rho_{x'}(r'))$ by the covering property of the greedy permutation. We finish the proof by showing that if $y$ is a neighbor of $x$ at scale $r$ then
$y$ is a sparse neighbor of $x'$ at scale $r'$. Indeed, by the
Covering Lemma, $B(y, r) \subset B(z, \rho_z(r'))$, where $z \coloneqq \pi(y,
r')$. Since $B(x, r)\cap B(y, r)\neq \varnothing$, we have $d(x',z) \leq
\rho_{x'}(r') + \rho_z(r')\leq 2r'$. Moreover, by the way we have chosen $x'$
and the definition of $\pi$, $\min(\ins(x'),\ins(z)) \geq
\frac{\epsilon}{(1+\epsilon)^2}r'$, so $z\in N_{G_{r'}}(x')$. We conclude that $y$
is a sparse neighbor of $x'$ at scale $r'$, as desired. 
\end{proof}

\restatelink{sparsepruning}

\begin{proof}
We fix $i$ and write $x = x_i$, $y = y_i$, and $s = s_i$. Since $s=\frac{(1+2\epsilon)(1+\epsilon)}{\epsilon}\ins(x) > \frac{(1+\epsilon)^2}{\epsilon}\ins(x)$, by the definition of $\pi$ we have that $y \neq x$ and $\ins(y) > \ins(x)$.

We aim to show that every simplex $\sigma\in N(\CUDR(r,k))$ containing $x$ has
$\sigma\cup\{y\}\in N(\CUDR(r,k))$ for every $r \geq s$.

Since $\rho_x(r)=\rho_x(s)$ for every $r\geq s$, an application of
item~\ref{item:monotonicity} of~\cref{lem:covering} gives
that $d(x, y) + \rho_x(r) = d(x, y) + \rho_x(s) \leq \rho_y(s) \leq \rho_y(r)$.
In turn, for every $z\in\sigma$, we have
\begin{align*}
  d(y,z)\leq d(y,x)+d(x,z) \leq d(y,x)+\rho_x(r)+\rho_z(r) \leq\rho_y(r)+\rho_z(r).
\end{align*}

It remains to show that $y$ has at least
$k$ sparse neighbors at scale $r$. Let $w$ be a sparse neighbor of $x$ at such a
scale $r$. By definition, there is a witness scale $\tau$ with $0 \leq \tau\leq\frac{1+\epsilon}{\epsilon}\ins(x)$.
Let $z=\pi(w,\tau)$ and $v=\pi(w,s)$. We have $d(x,z)\leq\rho_x(\tau)+\rho_z(\tau)$, and
note that $\tau\leq\frac{1+\epsilon}{\epsilon}\ins(x)
=s/(1+2\epsilon)\leq s$. Using the items of~\cref{lem:covering}, we have
\begin{alignat*}{2}
  d(y,v)
  &\leq d(y,x)+d(x,z)+d(z,w)+d(w,v)
  &\qquad&\text{(triangle inequality)}\\
  &\leq d(y,x)+\rho_x(\tau)+\rho_z(\tau)+d(z,w)+d(w,v)
  &&\text{(witness condition)}\\
  &\leq \rho_y(s)+\rho_z(\tau)+d(z,w)+d(w,v)
  &&\text{(item~\ref{item:monotonicity} with }\tau,s\text{)}\\
  &\leq \rho_y(s)+\frac{1+2\epsilon}{1+\epsilon}\tau+d(w,v)
  &&\text{(item~\ref{item:normal_cover} with }\tau\text{)}\\
  &\leq \rho_y(s)+\frac{s}{1+\epsilon}+d(w,v)
  &&\text{(since }\tau\leq s/(1+2\epsilon)\text{)}\\
  &\leq \rho_y(s)+\rho_v(s)
  &&\text{(item~\ref{item:sparse_cover} with }s/(1+\epsilon),s\text{).}
\end{alignat*}

To finish showing that $w$ is a sparse neighbor of $y$, we also check that $v$
satisfies $d(y, v) \leq \frac{2(1+\epsilon)^2}{\epsilon}\min(\ins(y),\ins(v))$.
As already remarked, by the definition of
$\pi$, we have that $\ins(y) > \frac{\epsilon}{1+\epsilon}s$, and, in addition, 
$\ins(v) > \frac{\epsilon}{(1+\epsilon)^2}s$. In turn,
\begin{equation*}
  d(y,v)\leq\rho_y(s)+\rho_v(s)\leq 2s
  <\frac{2(1+\epsilon)^2}{\epsilon}\min(\ins(y),\ins(v)).
\end{equation*}
Thus $y = v$ or $(y,v)$ is an edge of $G_s$. Now, $s\leq r$ and
$s<\frac{1+\epsilon}{\epsilon}\ins(y)$, and thus, such a scale $s$ satisfies the conditions for $w$ to be a sparse neighbor of $y$ at scale $r$.
We conclude that every sparse neighbor of $x$ at scale $r$ is also a
sparse neighbor of $y$ at that scale.
\end{proof}

\subsection{Computing the vertex staircases}\label{sec:appendix_computation}

We now describe in full the algorithm given in the computation part
of~\cref{sec:approximations}. Recall that we iterate over all events (the
appearance of an edge and the proximity changes) in increasing order of scale,
and maintain the partial vertex staircases after each event. These partial
vertex staircases are initialized with the corner $(0,1)$.

For each vertex $x$, we also maintain the \deff{found neighbors} of
$x$: the set of those $y\in X$ such that
$\pi(y, s)\in N_{G_s}(x)$ for some
$s\leq \min(r, \frac{1+\epsilon}{\epsilon}\ins(x))$. The found neighbors of $x$
are initialized with $\Set{x}$. In addition, we maintain the \deff{adjacency
  list} of $x$, meaning those $z$ with $z\in N_{G_r}(x)$ with $r\leq\frac{1+\epsilon}{\epsilon}\ins(z)$ (a
standard packing argument using the greedy permutation and the doubling dimension shows that this list has
$O(1)$ elements---see below).

For each edge with endpoints $x$ and $z$ of scale $r$, we update the partial
staircases as follows. We check for new found
neighbors of $x$ only if $r\leq \frac{1+\epsilon}{\epsilon}\ins(x)$. In that case, for each
$y\in \pi^{-1}(z, r)$ (we deal with the computation
of $\pi^{-1}(z, r)$ shortly), we check if $y$ is already a found neighbor of
$x$,
and add it if it is not---we call this operation a \deff{neighbor check}. We then
add a corner $(r,k)$ to the staircase of $x$, where $k$ is the number of
found neighbors. We do analogously for $z$.

For each proximity change of $y$ to $z$ at scale $r$, we iterate over
all $x$ in the adjacency list of $z$ and do another neighbor check: if $y$ is
not yet a found neighbor of $x$, we add $y$ to the found neighbors and add a new
corner in the staircase of $x$. Note that it is trivial to maintain
$\pi^{-1}(z, r)$ while processing the proximity changes.

The proximity changes can be
computed as part of Clarkson's algorithm to compute the greedy permutation; we
provide further details for completeness below.
Moreover, the number of proximity
changes is $O(n\log\spread)$, following the analysis of Har-Peled and
Mendel~\cite{har-peledFastConstructionNets2006a}. See previous work of Sheehy
and Sheth~\cite{sheehySketchingPersistenceDiagrams2021} for a similar use of
Clarkson's algorithm in a more complicated situation.

Thus, to obtain the claimed bound of $O(n\log\spread)$, it remains to bound
the number of neighbor checks. To do so, we follow the analysis of Har-Peled and
Mendel~\cite{har-peledFastConstructionNets2006a}. We divide the algorithm into
$O(\log\spread)$ phases and prove that during each phase we perform a constant
number of neighbor checks per point; see the proof
of~\cref{lem:sparse_computation} below.

\subparagraph{Algorithms for greedy permutations and proximity changes.} A
greedy permutation $(x_1, \dots, x_n)$ can be computed in quadratic time with
Gonzalez's algorithm~\cite{gonzalezClusteringMinimizeMaximum1985}, also known as
farthest point sampling: pick a random
point $x_1$, and iteratively pick $x_i$ among the farthest points from the
points already picked $x_1, \dots, x_{i-1}$. Note that the distance from $x_i$
to the closest point in $x_1,\dots, x_{i-1}$ is the insertion time $\ins(x_i)$
of $x_i$. To do the picking, at each iteration, we maintain, for each point $x_j$, the
subset $\Vor(x_j)$ of points closer to $x_j$ than to any other picked point (see~\cite{chubetGreedyPermutationsFinite2023}). After
picking a new point $x_i$, there are points $p\in \Vor(x_j)$ that $x_i$
``steals'' from another point $x_j$---those points whose closest point is now $x_i$---so we move them
from $\Vor(x_j)$ to $\Vor(x_i)$. These stolen points $p$ are precisely the
information we need to compute the proximity changes (apart from the insertion
times $\ins(x)$).

Extending the above, Clarkson's
approach~\cite{clarksonNearestNeighborSearching2003} also maintains a \deff{list
  of friends} for each point $x_i$: it contains at least those points $x_j$ such
that
picking a point $x_l\in \Vor(x_i)$ would result in $x_l$ stealing a point from
$x_j$. Thus, to update $\Vor(x_i)$ after picking a point it is only required
to look into the list of friends. The key is that we can remove from the list of friends of $x_i$ those points $x_j$ that, by the
triangle inequality, cannot be stolen from by adding points in
$\Vor(x_i)$. As such, we can also compute the proximity changes using this
approach. Moreover, the analysis of Har-Peled and
Mendel~\cite{har-peledFastConstructionNets2006a} shows that it can be done in
$O(n\log\Delta)$ time, for bounded doubling dimension.

\subparagraph{The adjacency list has $O(1)$ elements.} We now show that the
adjacency list described above has $O(1)$ elements. The argument is standard and is provided for completeness
(see also the proof of~\cref{lem:sparse_computation} below).
Recall that, for $x\in X$ and $r\geq 0$, we maintain the list of those $z$ such
that $z\in N_{G_r}(x)$ and $r \leq \frac{1+\epsilon}{\epsilon}\ins(z)$.
All such $z$ are contained in a ball
of radius $2r$ around $x$. In addition, we have $\ins(z) \geq \frac{\epsilon}{1 +\epsilon}r$. By the packing properties of
the greedy permutation, it follows that such $z$ are
$\frac{\epsilon}{1+\epsilon}r$-packed. The points in the adjacency list are thus
contained in a ball of radius $2r$ and $\frac{\epsilon}{1+\epsilon}r$-packed,
and thus, by bounded doubling dimension, there are $O(1)$ of them.

\restatelink{sparsecomputation}

\begin{proof}
As mentioned, we follow the analysis of Clarkson's algorithm by Har-Peled and Mendel~\cite{har-peledFastConstructionNets2006a}. We divide the processing of the events into phases. A phase starting at the event with scale $r_i$ consists of all the events with scale $r_i \leq r \leq 2 r_i$. We can divide the events into $\log\Delta$ phases, where $\Delta$ is the spread. We claim that, within each phase, a point is only involved in $O(1)$ neighbor checks, which finishes the proof.

A neighbor check on $y$ at scale $r$ is initiated by an $x$ with
$r\leq \frac{1+\epsilon}{\epsilon}\ins(x)$ and $z\coloneqq\pi(y,r)\in
N_{G_r}(x)$. By~\cref{lem:projection_covering}, $d(z,y)\leq
\frac{\epsilon}{1+\epsilon}r$.
In addition, $x$ is within distance $2r$ of
$z = \pi(y, r)$, so, by the triangle inequality,
\begin{equation*}
  d(x,y) \leq d(x,z)+d(z,y) \leq \frac{2+3\epsilon}{1+\epsilon}r
  \leq 2\frac{2+3\epsilon}{1+\epsilon}r_i.
\end{equation*}

Moreover, by the above we have $\ins(x)\geq \frac{\epsilon}{1+\epsilon}r$, and by the definition
of $\pi$ we have $\ins(z)>\frac{\epsilon}{(1+\epsilon)^2}r$. Hence, all points $x$ and $z$ involved in a neighbor check on $y$ in this phase are
$\frac{\epsilon}{(1+\epsilon)^2}r_i$-packed and lie in the ball of radius
$2\frac{2+3\epsilon}{1+\epsilon}r_i$ around $y$. By bounded doubling dimension,
there can only be $O(1)$ of them. Each pair $(x,z)$ can trigger at most one check
on $y$ when the edge $(x,z)$ appears and at most one when $y$ changes its
projection to $z$. In turn, $y$ can only be involved in $O(1)$ neighbor checks in each phase, as desired.

Each neighbor check takes constant time if we store,
for each $y$, the points $x$ that have found $y$ and with 
$r\leq\frac{1+\epsilon}{\epsilon}\ins(x)$.  Each such $x$ lies within
$\bigl(2+\frac{\epsilon}{1+\epsilon}\bigr)r$ of $y$ and has
$\ins(x)\geq\frac{\epsilon}{1+\epsilon}r$, so by packing the list has $O(1)$
elements.

For a simplex of at least two vertices, its staircase is the upper staircase of
its vertex staircases, intersected with the scales at least its largest edge
weight. The minimum insertion time of such a simplex lies in $[\delta,D]$, where
$\delta$ and $D$ are the minimum and maximum distances between distinct points in $X$, hence in $[R,2R)$ for some
$R=2^j\delta$ with $0\leq j\leq\log\spread$.  Fix a point $x$ and such an $R$,
and consider the simplices containing $x$ whose minimum insertion time is in
$[R, 2R)$. By~\eqref{eq:sparse_graph_def}, all these vertices are within $4bR$
of a vertex attaining the minimum, where $b\coloneqq\frac{(1+\epsilon)^2}{\epsilon}$, so they are $R$-packed and lie in $B(x,8bR)$.
By bounded doubling dimension, there are $O(1)$ such simplices for each phase, so
each vertex staircase is read $O(\log\spread)$ times. Now, the vertex
staircases have $O(n)$ corners altogether, by~\cref{thm:size_grades}, and thus
this takes $O(n\log\spread)$ time.
\end{proof}

\section{Further details on experimental evaluation}
\label{app:experimental_details}
We provide a bit more information on our experimental setup.
As mentioned in the main body, we have implemented the vertex domination, the edge removal and the
upset removal strategy as exposed in Section~\ref{sec:domination}.
One insight about the edge removal algorithm is that it is beneficial to run the
algorithm several times: indeed, removing edges from the graph can cause domination of edges
that have not been dominated before. We observed that further iterations of the algorithm are typically
very fast (because many edges have been removed). While not removing as many edges as the first
iteration, they still have a non-negligible effect on the output size as seen in Tables~\ref{tbl:compare_variants_times} and~\ref{tbl:compare_variants_sizes}. We used 5 iterations as the default in our
optimized variants of the algorithm.

As we see in Table~\ref{tbl:compare_variants_sizes}, each
domination-based technique leads to a smaller complex size,
and Table~\ref{tbl:compare_variants_times} shows that this also leads to a faster computation of the
complex, except in the case of upset removal. Our implementation also allows repeating the upset
removal procedure several times which leads to a further (small) reduction in the size, but we
did not use this variant for the benchmark because the running time increases significantly.

Tables~\ref{tbl:compare_variants_times} and~\ref{tbl:compare_variants_sizes} do not rule out
the possibility that one optimization technique subsumes another: for instance, maybe edge removal
alone suffices to reduce the complex size without prior vertex domination. Therefore, we also tested
various other combinations to ensure that all techniques are relevant. We briefly describe the outcome
and omit a tabular presentation of the results~-- see the supplementary material for the numerical data.

\begin{itemize}
\item We switched off all domination-based techniques and only used the sparsification algorithm
  (with $\eps=0.5$). Both the runtime and the file size were consistently worse in comparison
  to the sparsification approach employing the domination techniques, often by a factor of
  more than 10. This underlines once more that it is the combination of domination and sparsification
  that yields best results.
\item We switched off the edge removal procedure and directly ran the upset removal. Strictly speaking,
  the edge removal is redundant because if an edge is dominated, each of its upsets is also dominated,
  so the upset removal will just remove all of them. Indeed, doing so typically yields a file that is
  smaller than what is obtained when using only edge removals (doing one iteration). Still, because
  the upset removal test is much more costly than the edge removal test, the running time
  is much worse, typically by a factor of 3--10 (and the factor seems to increase for larger instances).
  We conclude that the edge removal procedure is an important step to quickly filter out many upsets
  at once.
\item We switched off the vertex domination procedure but still use 5 iterations of edge removal
  and the upset removal as before. We observed that for full deg-rips instances (i.e., where no
  maximum scale was specified), the runtime and the file size increase significantly (by a factor of $5$
  typically). However, for sparser input graphs (i.e., maximum scale is set), there was no
  significant difference. We conclude that vertex domination is mostly useful for dense graphs.
  Still, because the vertex domination algorithm is rather inexpensive compared to the remaining
  steps, we advise employing vertex domination by default.
\end{itemize}

\begin{table}
  \begin{tabular}{c|cc|ccccc|cc}
    & & & \multicolumn{5}{c|}{Compression} & \multicolumn{2}{c}{Approximation} \\
      Type & n & scale & vanilla & +v-dom & +e-rm & +e-rm*5 & +upset & +$\eps=0.1$ & +$\eps=0.5$ \\
      \hline
      \multirow{9}{*}{swiss-roll}
      & 100 &\multirow{3}{*}{100\%} & 83.4 & 2.5 & 0.23 & 0.17 & 0.29 & 0.36 & 0.15 \\
      & 200 & & $>$300 & 105 & 4.98 & 2.99 & 3.19 & 5.94 & 0.81 \\
      & 400 & & --- & --- & 71 & 24.9 & 30.7 & 43.7 & 2.76 \\
      \cline{2-10}
      & 600 & \multirow{3}{*}{10\%} & 37.7 & 21.2 & 2.05 & 1.46 & 2.1 & 1.87 & 0.71 \\
      & 700 & & 65.9 & 41.8 & 3.18 & 2.17 & 3.2 & 2.84 & 0.97 \\
      & 800 & & 144 & 105 & 6.05 & 4.87 & 5.55 & 4.69 & 1.38 \\
      \cline{2-10}
      & 1500 & \multirow{3}{*}{2\%} & 9.33 & 7.77 & 2.3 & 2.25 & 2.73 & 2.55 & 1.34 \\
      & 2000 & & 35.1 & 27.8 & 7.66 & 7.83 & 8.5 & 7.95 & 3.12 \\
      & 4000 & & $>$300 & $>$300 & 119 & 126 & 113 & 98.5 & 19.4 \\
      \hline
      \multirow{9}{*}{torus}
      & 100 & \multirow{3}{*}{100\%} & 65 & 1 & 0.16 & 0.11 & 0.2 & 0.2 & 0.15 \\
      & 200 & & $>$300 & 49.4 & 3.3 & 1.84 & 2.59 & 2.67 & 1.39 \\
      & 400 & & --- & $>$300 & 52.1 & 31.6 & 36.9 & 37.1 & 11.5 \\
      \cline{2-10}
      & 700 & \multirow{3}{*}{10\%} & 52.4 & 51.8 & 5.08 & 3.92 & 4.58 & 4.34 & 1.84 \\
      & 800 & & 116 & 131 & 9.35 & 7.09 & 7.79 & 7.22 & 2.51 \\
      & 900 & & 198 & 213 & 21.1 & 19.5 & 15.4 & 14.8 & 3.12 \\
      \cline{2-10}
      & 1500 & \multirow{3}{*}{2\%} & 7.72 & 8.78 & 2.07 & 1.86 & 2.62 & 2.61 & 1.88 \\
      & 2000 & & 28.9 & 30.7 & 7.75 & 5.88 & 7.75 & 7.79 & 4.43 \\
      & 4000 & & $>$300 & $>$300 & 104 & 88.3 & 88.9 & 85.8 & 30.1 \\
      \hline
      \multirow{9}{*}{cube}
      & 100 & \multirow{3}{*}{100\%} & 80.4 & 5.44 & 1.78 & 0.49 & 0.72 & 0.72 & 0.69 \\
      & 200 & & $>$300 & 163 & 35.3 & 7.52 & 10.4 & 10.6 & 10.8 \\
      & 400 & & --- & --- & $>$300 & 222 & 216 & 229 & 233 \\
      \cline{2-10}
      & 600 & \multirow{3}{*}{10\%} & 12 & 12.1 & 10.4 & 8.7 & 13.2 & 13.3 & 13.7 \\
      & 700 & & 28.3 & 28.2 & 19.8 & 18.2 & 26.2 & 25.2 & 25.3 \\
      & 800 & & 43.8 & 48.2 & 36.9 & 28.9 & 45.9 & 45.9 & 49.6 \\
      \cline{2-10}
      & 1500 &  \multirow{3}{*}{2\%} & 3.19 & 2.81 & 2.5 & 2.7 & 4.23 & 4.57 & 4.28 \\
      & 2000 & & 9.82 & 9.75 & 7.84 & 7.37 & 13.6 & 13.6 & 13.2 \\
      & 4000 & & 162 & 143 & 133 & 142 & 266 & 243 & 265 \\
      \hline
      \multirow{3}{*}{senate} & \multirow{3}{*}{103}
      & 20\% & 1.19 & 0.27 & 0.02 & 0.02 & 0.02 & 0.02 & 0.03 \\
    & & 50\% & 7.1 & 1.59 & 0.09 & 0.05 & 0.09 & 0.09 & 0.13 \\
    & &100\% & 93 & 4.25 & 0.23 & 0.15 & 0.2 & 0.24 & 0.4 \\
      \hline
      \multirow{3}{*}{celegans} & \multirow{3}{*}{297}
      &  20\% & 86 & 0.59 & 0.07 & 0.07 & 0.09 & 0.09 & 0.11 \\
    & &  50\% & $>$300 & 13 & 0.62 & 0.54 & 0.77 & 0.91 & 0.95 \\
    & & 100\% & --- & 65.5 & 2.31 & 1.39 & 1.64 & 2.59 & 4.94 \\
      \hline
      \multirow{3}{*}{network} & \multirow{3}{*}{379}
      &  20\% & 101 & 0.34 & 0.09 & 0.09 & 0.11 & 0.12 & 0.16 \\
    & &  50\% & $>$300 & 1.29 & 0.2 & 0.19 & 0.23 & 0.28 & 0.3 \\
    & & 100\% & --- & 1.39 & 0.46 & 0.46 & 0.48 & 0.83 & 1.66 \\
      \hline
      \multirow{3}{*}{hiv} & \multirow{3}{*}{1088}
      &   5\% & 263 & 38.1 & 1.08 & 0.54 & 0.69 & 0.7 & 0.72 \\
    & &  20\% & --- & $>$300 & 4.36 & 1.7 & 2.18 & 2.25 & 2.22 \\
    & & 100\% & --- & --- & --- & 104 & 85.7 & 86.7 & 86.7 \\
      \hline
      \multirow{3}{*}{dragon} & \multirow{3}{*}{2000}
      &   5\% & $>$300 & $>$300 & 54.4 & 23.8 & 31.9 & 27.2 & 9.9 \\
    & &  10\% & --- & --- & $>$300 & 226 & 249 & 186 & 27.4 \\
    & & 100\% & --- & --- & --- & --- & --- & --- & 112 \\
    \end{tabular}
  \caption{Running times (in seconds) of the different variants of our algorithm. From left to right:
    Type of input, number of points, percentage of edges included. ``vanilla'' is the standard bifiltration
    creation without optimization, ``+v-dom'': with vertex domination enabled, ``+e-rm'' with edge removal
    enabled (additionally), ``+e-rm*5'' with 5 iterations of edge removal, ``+upset'' with upset removal
    enabled (additionally). The two epsilon versions additionally simplify using sparsification with
    that parameter.}
    \label{tbl:compare_variants_times}
\end{table}

\begin{table}
  \begin{tabular}{c|cc|ccccc|cc}
    & & & \multicolumn{5}{c|}{Compression} & \multicolumn{2}{c}{Approximation} \\
      Type & n & scale & vanilla & +v-dom & +e-rm & +e-rm*5 & +upset & +$\eps=0.1$ & +$\eps=0.5$ \\
      \hline
      \multirow{9}{*}{swiss-roll}
      & 100 & \multirow{3}{*}{100\%} & 1.4G & 50M & 4.8M & 3.6M & 668K & 820K & 444K \\
    & 200 & & --- & 2.0G & 102M & 60M & 8.6M & 14M & 2.4M \\
      & 400 & & --- & --- & 2.0G & 709M & 73M & 116M & 9.3M \\
      \cline{2-10}
      & 600 & \multirow{3}{*}{10\%} & 588M & 387M & 39M & 32M & 4.7M & 4.6M & 2.1M \\
      & 700 & & 1.3G & 810M & 60M & 49M & 7.0M & 6.2M & 2.8M \\
      & 800 & & 2.9G & 2.2G & 126M & 99M & 11M & 9.7M & 4.1M \\
      \cline{2-10}
      & 1500 &  \multirow{3}{*}{2\%} & 142M & 123M & 40M & 34M & 7.9M & 7.5M & 4.1M \\
      & 2000 & & 522M & 484M & 157M & 135M & 27M & 25M & 11M \\
      & 4000 & & --- & --- & 2.9G & 2.4G & 334M & 295M & 67M \\
      \hline
      \multirow{9}{*}{torus}
      & 100 & \multirow{3}{*}{100\%} & 1.4G & 18M & 2.6M & 2.0M & 640K & 628K & 512K \\
      & 200 & & --- & 906M & 79M & 45M & 8.0M & 8.3M & 5.9M \\

      & 400 & & --- & --- & 1.4G & 668M & 153M & 160M & 56M \\
      \cline{2-10}
      & 700 & \multirow{3}{*}{10\%} & 1.1G & 1.1G & 121M & 78M & 12M & 12M & 6.0M \\
      & 800 & & 2.5G & 2.5G & 239M & 149M & 19M & 18M & 8.1M \\
      & 900 & & 4.5G & 4.4G & 545M & 385M & 31M & 33M & 11M \\
      \cline{2-10}
      & 1500 & \multirow{3}{*}{2\%} & 122M & 118M & 37M & 31M & 8.0M & 8.0M & 5.7M \\
      & 2000 & & 522M & 515M & 141M & 115M & 24M & 23M & 14M \\
      & 4000 & & --- & --- & 2.6G & 1.8G & 212M & 205M & 90M \\
      \hline
      \multirow{9}{*}{cube}
      & 100 & \multirow{3}{*}{100\%} & 1.5G & 106M & 35M & 9.1M & 3.8M & 3.8M & 3.8M \\
      & 200 & & --- & 3.8G & 966M & 200M & 75M & 75M & 75M \\
      & 400 & & --- & --- & --- & 4.9G & 1.9G & 1.9G & 2.0G \\
      \cline{2-10}
      & 600 & \multirow{3}{*}{10\%} & 226M & 225M & 165M & 144M & 118M & 118M & 118M \\
      & 700 & & 459M & 456M & 353M & 307M & 253M & 253M & 253M \\
      & 800 & & 856M & 853M & 674M & 577M & 483M & 483M & 483M \\
      \cline{2-10}
      & 1500 &  \multirow{3}{*}{2\%} & 39M & 39M & 30M & 29M & 25M & 25M & 25M \\
      & 2000 & & 130M & 129M & 105M & 99M & 88M & 88M & 88M \\
      & 4000 & & 2.8G & 2.8G & 2.4G & 2.3G & 2.1G & 2.1G & 2.1G \\
      \hline
      \multirow{3}{*}{senate} & \multirow{3}{*}{103}
      &  20\% & 18M & 3.8M & 224K & 128K & 52K & 52K & 52K \\
   &  &  50\% & 141M & 30M & 1.4M & 796K & 220K & 232K & 312K \\
   &  & 100\% & 1.6G & 77M & 4.5M & 2.3M & 456K & 544K & 1.4M \\
      \hline
      \multirow{3}{*}{celegans} & \multirow{3}{*}{297}
      &  20\% & 1.5G & 8.6M & 320K & 248K & 148K & 148K & 192K \\
    & &  50\% & --- & 269M & 13M & 7.7M & 3.4M & 4.3M & 5.0M \\
    & & 100\% & --- & 1.5G & 50M & 25M & 4.9M & 7.6M & 21M \\
      \hline
      \multirow{3}{*}{network} & \multirow{3}{*}{379}
      &   20\% & 1.9G & 5.2M & 288K & 244K & 128K & 124K & 272K \\
    & &  50\% & --- & 20M & 652K & 520K & 192K & 268K & 504K \\
    & & 100\% & --- & 23M & 856K & 700K & 212K & 1000K & 4.7M \\
      \hline
      \multirow{3}{*}{hiv} & \multirow{3}{*}{1088}
      &   5\% & 3.1G & 447M & 11M & 2.9M & 1.1M & 1.1M & 1.1M \\
    & &  20\% & --- & --- & 45M & 11M & 3.0M & 3.0M & 3.0M \\
    & & 100\% & --- & --- & --- & 1.1G & 210M & 210M & 210M \\
      \hline
      \multirow{3}{*}{dragon} & \multirow{3}{*}{2000}
      &   5\% & --- & --- & 1.1G & 547M & 83M & 77M & 32M \\
    & &  10\% & --- & --- & --- & 4.9G & 1.2G & 935M & 117M \\
    & & 100\% & --- & --- & --- & --- & --- & --- & 558M \\

    \end{tabular}
  \caption{Resulting file sizes for the same variants as in Table~\ref{tbl:compare_variants_times}.
  ``K'', ``M'', ``G'' stand for kilobytes, megabytes, gigabytes, respectively.}
    \label{tbl:compare_variants_sizes}
\end{table}

\end{appendix}

\end{document}